\documentclass[twocolumn]{aastex631}

\usepackage{amsmath}
\usepackage{tabularx}
\usepackage{natbib}
\usepackage{float}

\usepackage{footnote}
\usepackage{academicons}
\usepackage[LGRgreek]{mathastext}
\usepackage[normalem]{ulem}
\usepackage[toc,page]{appendix}
\usepackage[caption=false]{subfig}
\usepackage[T1]{fontenc}
\usepackage{soul}
\usepackage{hyperref}

\newcommand{\longtarget}{HD 15337 b }
\newcommand{\jedi}{\texttt{ExoTiC-JEDI} }

\newcommand{\tiberius}{\texttt{Tiberius} }

\newcommand{\stsci}{STScI }
\newcommand{\compass}{\citep{alam2024jwstcompassnearmidinfrared, alderson2024jwstcompassnirspecg395htransmission, Scarsdale_2024_175, Wallack2024, wallack_402c, AdamsRedai_2025_gj357b, Alderson_2025, Teske_2025_776c, NatashaLTT1445Ab, meech_260b}}

\begin{document}

\title{JWST COMPASS: NIRSpec/G395H Observations of super-Earth HD 15337 b}

\email{akgagneb@ucsc.edu}
\author[0009-0003-2576-9422]{Anna Gagnebin}
\affiliation{Department of Astronomy and Astrophysics, University of California, Santa Cruz, 1156 High Street, Santa Cruz, CA 95060, USA}

\author[0000-0003-1240-6844]{Natasha E. Batalha}
\affiliation{NASA Ames Research Center, Moffett Field, CA  94035, USA}

\author[0000-0001-5253-1987]{Tyler A. Gordon}
\affiliation{Department of Astronomy and Astrophysics, University of California, Santa Cruz, 1156 High Street, Santa Cruz, CA 95060, USA}
\affiliation{Department of Astronomy, The University of Arizona, 933 N. Cherry Avenue, Tucson, AZ 85721, USA}

\author[0000-0003-0354-0187]{Nicole L. Wallack}
\affiliation{Earth and Planets Laboratory, Carnegie Institution for Science, 5241 Broad Branch Road, NW, Washington, DC 20015, USA}

\author[0000-0002-7030-9519]{Natalie M. Batalha}
\affiliation{Department of Astronomy and Astrophysics, University of California, Santa Cruz, 1156 High Street, Santa Cruz, CA 95060, USA}

\author[0000-0002-8949-5956]{Artyom Aguichine}
\affiliation{Department of Astronomy and Astrophysics, University of California, Santa Cruz, 1156 High Street, Santa Cruz, CA 95060, USA}
\affiliation{Universidad Nacional Autónoma de México. Instituto de Astronomía. A.P. 106, 22800. Ensenada, B.C. , México}

\author[0000-0003-3980-7808]{Yao Tang}
\affiliation{Department of Astronomy and Astrophysics, University of California, Santa Cruz, 1156 High Street, Santa Cruz, CA 95060, USA}

\author[0000-0003-2862-6278]{Angie Wolfgang}
\affiliation{Eureka Scientific Inc., 2452 Delmer Street Suite 100, Oakland, CA 94602-3017}

\author[0000-0002-0413-3308]{Nicholas F. Wogan}
\affiliation{NASA Ames Research Center, Moffett Field, CA 94035, USA}

\author[0009-0008-2801-5040]{Johanna Teske}
\affiliation{Earth and Planets Laboratory, Carnegie Institution for Science, 5241 Broad Branch Road, NW, Washington, DC 20015, USA}
\affiliation{The Observatories of the Carnegie Institution for Science, 813 Santa Barbara St., Pasadena, CA 91101, USA}

\author[0000-0003-3623-7280]{Nicholas Scarsdale}
\affiliation{Instituto de Astrofísica de Andalucía -- CSIC, Glorieta de la Astronomía s/n, 18008, Granada, Spain}

\author[0000-0002-6721-3284]{Sarah E. Moran}
\affiliation{Space Telescope Science Institute, 3700 San Martin Drive, Baltimore MD 21218, USA}
\affiliation{NHFP Sagan Fellow}

\author[0000-0002-7500-7173]{Annabella Meech}
\affiliation{Space Telescope Science Institute, 3700 San Martin Drive, Baltimore MD 21218, USA}

\author[0000-0003-3204-8183]{Mercedes L\'opez-Morales}
\affiliation{Space Telescope Science Institute, 3700 San Martin Drive, Baltimore MD 21218, USA}

\author[0000-0002-8518-9601]{Peter Gao} 
\affiliation{Earth and Planets Laboratory, Carnegie Institution for Science, 5241 Broad Branch Road, NW, Washington, DC 20015, USA}

\author[0000-0001-8703-7751]{Lili Alderson}
\affiliation{Department of Astronomy, Cornell University, 122 Sciences Drive, Ithaca, NY 14853, USA}

\author[0000-0003-4157-832X]{Munazza K. Alam}
\affiliation{Space Telescope Science Institute, 3700 San Martin Drive, Baltimore MD 21218, USA}


\begin{abstract}
We present a $2.87-5.14$ $\mu m$ JWST NIRSpec/G395H transmission spectrum of the $1.77$ $R_{\oplus}$, 6.5 $M_{\oplus}$, $T_{eq} = 1006$ $K$ super-Earth HD 15337 b (also known as TOI-402.01). This planet is located in a multi-planet system around a bright (V=9) K1 star. Using the reduction pipelines \jedi and \texttt{Eureka!}, we extract a spectrum at a resolution of $\sim30$ pixels/bin, which results in 42 bins for NRS1 and 67 bins for NRS2, both with widths $\sim0.2$ $\mu m$. This corresponds to a median resolution of $R\sim160$ for NRS1 and $R\sim220$ for NRS2 with a median transit depth precision of $\sim31$ ppm. The spectrum is consistent with a flat line when 
allowing for an offset between the two detectors. 
At this precision, we rule out
atmospheres $<50\times$ solar metallicity.  
\longtarget is the final planet in the COMPASS program and, as the shallowest transit of the 11 planets observed, produces a featureless transmission spectrum.  It is also the final planet in our sample of dual-planet systems, with its sister planet HD 15337 c serving as the further-out sub-Neptune in the system. 







\end{abstract}




\section{Introduction}\label{sec:intro}

Super-Earth and sub-Neptune exoplanets make up a significant proportion of the exoplanets in our Galaxy, constituting the majority of planets discovered around F-, G-, and K-type stars \citep{Fressin_2013, Batalha_2014, dattilo2024}. These are planets with radii from 1 to 4 $R_{\oplus}$ \citep{Rosário2024} that lie on either side of the radius valley \citep{Fulton_2017} (where planets below $1.5-2 R_{\oplus}$ are generally considered super-Earths and those larger are generally considered sub-Neptunes). 
Neither of these classes of planets, however, have a Solar System analog. Super-Earths in particular are interesting as there are multiple planets in our solar system that have bulk compositions similar to Earth -- including Venus as the most similar  \citep[e.g.,][]{sotin07} -- yet none are larger than Earth. This leaves open the question of how and where these planets form, what their atmospheres consist of (and whether they even have atmospheres), the makeup of the planet itself, and possible impacts on their habitability.



With the launch of JWST in 2021 December, we are now uniquely positioned as a field to study the atmospheres of these smaller planets. In particular, the Near-InfraRed Spectrograph (NIRSpec) instrument \citep{nirspec} has been shown to operate at the sensitivity necessary to determine the makeup of sub-Neptune and super-Earth atmospheres \citep[e.g.,][]{Madhusudhan2023_k218b, Benneke2024, Piaulet_Ghorayeb_2024_gj9827, Wogan2024_k218b}. 
Previous transit observations of super-Earths observed with NIRSpec/G395H in the bright objects time series (BOTS) mode include 
GJ 486 b \citep{Moran_2023}, GJ 1132 b \citep{May_2023}, TOI-836 b \citep{alderson2024jwstcompassnirspecg395htransmission}, L 98-59 c \citep{Scarsdale_2024_175} and d \citep{Banerjee_2024, Gressier_2024}, TOI-1685 b \citep{Luque2025}, TOI-776 b \citep{Alderson_2025}, and GJ 357 b \citep{AdamsRedai_2025_gj357b}. These are largely consistent with featureless spectra, with only GJ 486 b, GJ 1132 b, and L 98-59 d showing initial signs of spectral features. However, recent eclipse observations of GJ 486 b conclude that the body is likely airless \citep{Mansfield486}, and follow-up observations of GJ 1132 b with NIRSpec/G395M are consistent with a flat spectrum \citep{Bennett25}.  


We continue the work of exploring the atmospheres of $1-4R_{\oplus}$ planets in the Compositions Of Mini-Planet Atmospheres for Statistical Study (COMPASS) program (JWST Cycle 1 GO-2512, \citealt{Batalha2021}), which was developed with the goal to investigate the transition from primordial to secondary outgassed atmospheres in super-Earths and sub-Neptunes. In pursuit of this, COMPASS obtained transmission spectra of 11 sub-Neptune and super-Earth targets with JWST NIRSpec/G395H, including three systems in which two planets are observed, 
in order to conduct additional intra-system comparisons. The full procedure for how these targets were chosen is outlined in \citet{Batalha2023}. So far, observations for 10 out of the 11 COMPASS targets have been published \compass, all of which show featureless spectra. 

One of the two-planet systems observed by COMPASS is HD 15337, an old, slowly rotating (see Table \ref{tab:properties}), and relatively inactive \citep{activity} K1 dwarf with two confirmed planets: HD 15337 b (this work) and HD 15337 c \citep{wallack_402c}. Except where noted, Table \ref{tab:properties} lists the system properties reported by \citet{Rosário2024}. The inner super-Earth HD 15337 b (P $\sim4.76$ days) was 
first discovered in 2019 independently by both  \citet{Dumusque2019a} and \citet{Gandolfi2019}, and the properties of both planets in the system were updated by \citet{Rosário2024} using additional radial  velocity measurements. HD 15337 b makes an interesting target for observation due to its location on the mass-radius diagram -- below the mass-radius valley, but at the higher end of super-Earths -- and due to its high equilibrium temperature of $1006^{+13}_{-14}$K \citep{Gandolfi2019}. Such a high equilibrium temperature makes the planet more likely to experience atmospheric escape \citep[e.g.,][]{Zahnle2017} (see \S \ref{subsec:esc_mod}) and is too high for species like $CH_4$ to be present \citep{2013ApJ...777...34M}. At a mass of $6.5\pm0.4\ M_{\oplus}$ and a radius of $1.77^{+0.03}_{-0.03}\ R_{\oplus}$, the density of HD 15337 b is $6.45^{+0.52}_{-0.51}\ g$ $cm^{-3}$ \citep{Rosário2024}, which  
implies that this planet is likely 
rocky \citep{luque_density, Unterborn_2023}.  HD 15337 c, on the other hand, is a sub-Neptune with an orbital period of $\sim 17.18$ days, a mass of $6.8^{+1.3}_{-1.1}\ M_{\oplus}$, and a radius of $2.53^{+0.09}_{-0.08}\ R_{\oplus}$ \citep{wallack_402c, Rosário2024}. Recent transit observations of HD 15337 c shows signs of transit timing variations, potentially pointing to a third planet in the system \citep{wallack_402c}. 

In this work, we present the JWST NIRSpec/G395H transmission spectrum of super-Earth HD 15337 b (also known as TOI 402.01) from $2.87 - 5.14$ $\mu m$. In \S \ref{sec:obs and reduction}, we describe the observations taken as well as our data reduction processes. In \S \ref{sec:wlcfit}, we outline our light-curve modeling and determine the resulting planetary parameters. We present the final spectra in \S \ref{sec:spec}, display the best-fit models in \S \ref{sec:feature}, and constrain the atmospheric properties in \S \ref{sec:modeling}. Finally, we discuss the results and modeling of the planetary interior and atmospheric escape in \S\ref{sec:discussion} and present our final conclusions in \S \ref{sec:conclusion}.

\begin{table}
    \centering

    \begin{tabular}{c|c}
 \multicolumn{2}{c}{\textbf{HD 15337 Stellar Parameters}}\\\hline
         $T_{eff,\star}$ (K)& $5131 \pm 74$\\\hline
 Apparent Magnitude (V band)&9\\\hline
         log $g$ (cgs) [spec]& $4.37\pm 0.08$\\\hline
         [Fe/H] (dex)& $0.03\pm0.04$\\\hline
         $R_{\star}$ $(R_{\odot})$& $0.855\pm0.008$\\\hline
         $M_{\star}$ $(M_{\odot})$\footnote{We use the value reported in Table 3 of \cite{Rosário2024} , which results from a joint analysis of transit and radial velocity data.}& $0.829\pm0.038$\\\hline
         Isochronal Age (Gyr)& $9.6^{+3.8}_{-3.9}$\\\hline
         $\rho_{\star}$ $(\rho_{\odot})$& $1.334^{+0.075}_{-0.079}$\\\hline
 Stellar Rotation Period (days)&36.5\\\hline
  $\rho_p$ $(g$ $cm^{-3})$&$6.458^{+0.518}_{-0.510}$\\ \hline
 $log(R'_{HK})$\footnote{From \citet{Dumusque2019a}}&-4.91\\\hline \hline
 \multicolumn{2}{c}{\textbf{HD 15337 b Parameters}}\\
\hline
 Orbital Period (days)&$4.7559804^{+0.0000062}_{-0.0000037}$                \\\hline
 $R_p/R_\star$&$0.01898^{+0.00030}_{-0.00026}$\\\hline
 $R_p$ $(R_{\oplus})$&$1.770^{+0.032}_{-0.030}$\\\hline
 $M_p$ $(M_{\oplus})$&$6.519^{+0.409}_{-0.400}$\\\hline
 $T_{eq}$ (K)\footnote{From \citet{Dumusque2019a}}&$1006^{+13}_{-14}$\\\hline
 Eccentricity&$0.058^{+0.022}_{-0.016}$\\\hline
 $\omega$ (deg)&$71.62^{+52.51}_{-40.30}$\\\hline
 Inclination (deg)&$89.30^{+0.48}_{-0.57}$\\\hline
 $T_0$ (BJD)&$2458411.4623^{+0.0008}_{-0.0013}$\\\hline
 $a/R_\star$\footnote{Calculated from the $\rho_\star$ reported by \citet{Rosário2024} using equations 18 and 19 from \citet{Seager_2003}}&$13.104^{+0.246}_{-0.259}$\\
    \end{tabular}
\caption{System Properties for HD 15337 b and its host star from \citet{Rosário2024}, except where noted.}
\label{tab:properties}

\end{table}

\section{Observations and Data Reduction} \label{sec:obs and reduction}

\begin{figure}
\centering

\subfloat{%
  \includegraphics[width=0.5\textwidth]{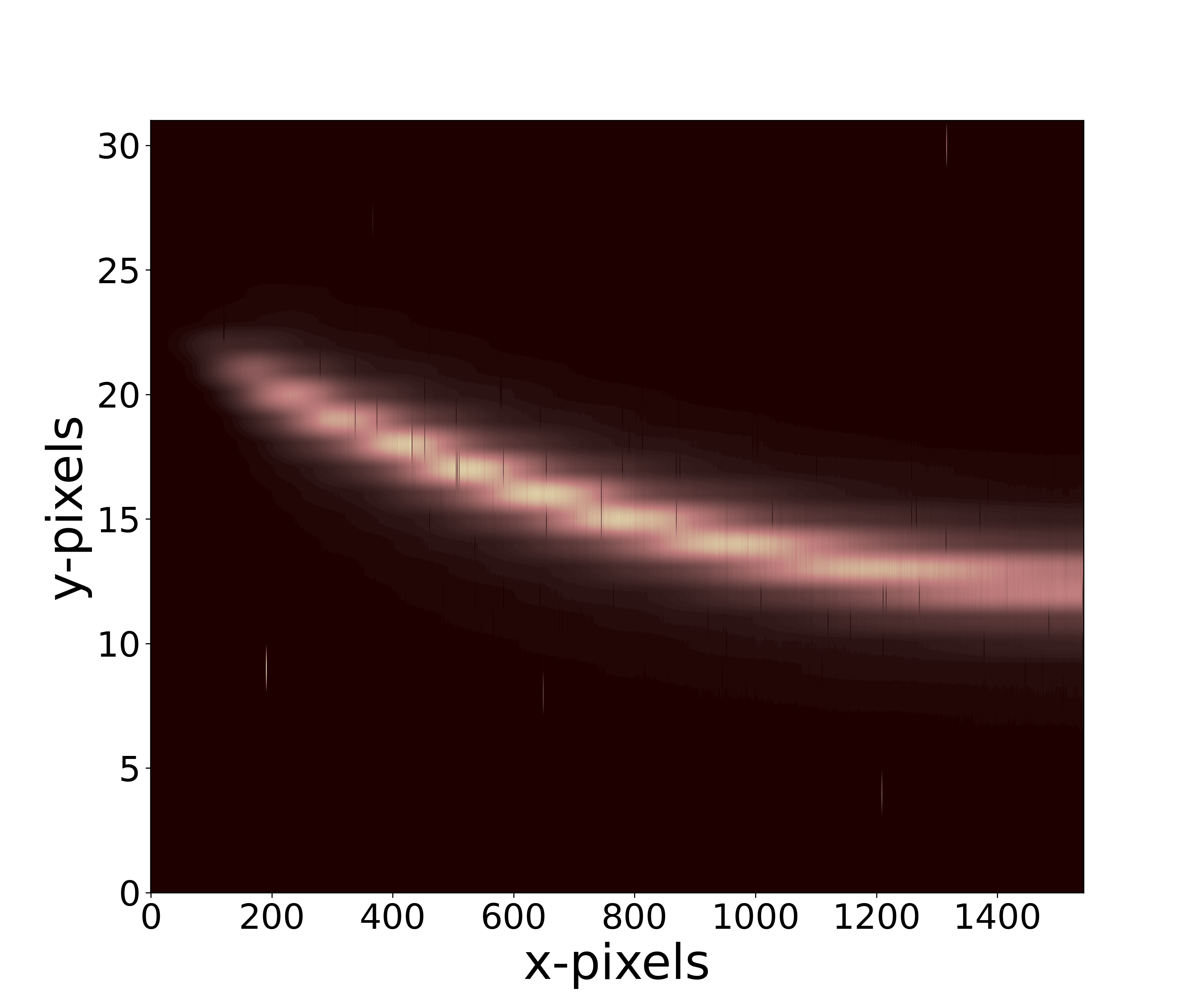}
  \put(-260, 205){\scriptsize \textbf{(a)}}%
  \label{fig:raw_nrs1}
}\hfill
\subfloat{%
  \includegraphics[width=0.5\textwidth]{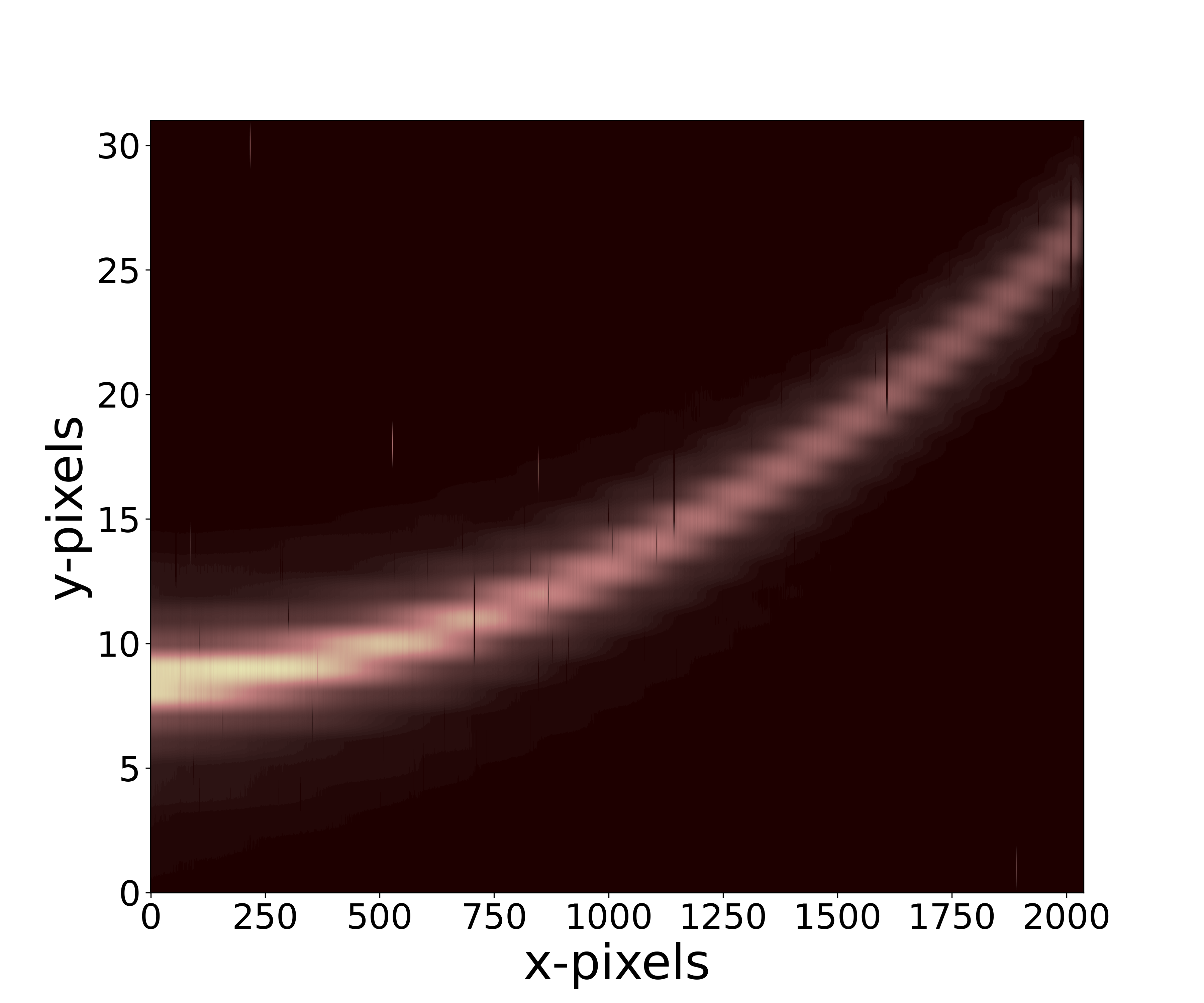}%
  \put(-260, 205){\scriptsize \textbf{(b)}}%
  \label{fig:raw_nrs2}
}
\caption{Median time stamp of the raw data (after flagging and replacing dead pixels using \jedi) of the transit of HD 15337 b taken with JWST NIRSpec/G395H as part of the COMPASS program with (a) NRS1 on the top and (b) NRS2 on the bottom (b). NRS1 has pixels 0-500 removed because they do not include the trace, as well as the last five x-pixels as they are dead. NRS2 also has the first and last five x-pixels removed.}
\label{fig:rawdat}
\end{figure}

We observed a single transit of HD 15337 b between 2023 July 16 21:49:04 (UTC) and 2023 July 17 06:03:25 (UTC) using JWST NIRSpec in the high-resolution ($R\sim2,700$) G395H grating. 
This observing setup spans $2.87-5.14$ $\mu m$ with a gap between the two detectors (NRS1 and NRS2) from $3.69-3.79$ $\mu m$. The observation was carried out in NIRSpec Bright Object Time Series (BOTS) mode with the SUB2048 subarray and F290LP filter in the NRSRAPID readout mode. Each of the pixels of both NRS1 and NRS2 project to $0.1''$ on the sky and all NIRSpec BOTS observations further narrow down the field of view to $1.6''\times1.6''$ using the S1600A1 aperture. We used 4 groups per integration\footnote{At the time of the proposal submission, the JWST ETC predicted that six groups as the maximum number before saturation. Presently, the JWST ETC predicts this number is five groups, assuming the same set-up.} with 5500 total integrations per exposure, with a total exposure time of 24,917.64 seconds ($\sim6.92$ hr) -- which covers the transit duration ($\sim2.5$ hr) as well as pre- and post-transit baseline.  The raw data for the median time stamp after flagging and replacing dead pixels are shown in Figure \ref{fig:rawdat}.

We do note the presence of a stellar companion that was first 
confirmed by \citet{An_Brandt_Brandt_Venner_2025}. This is a dim companion, with $\Delta m \space \sim\space 9.33$ mag at 832 nm \citep{Rosário2024} and $\Delta m = 3.8$ mag in the Kcont filter on Keck/NIRC2 \citep{zhang2025b}.  In observations taken by Keck/NIRC2 on 2023 July 27 -- just 10 days after we observed the transit of HD 15337 b -- \citet{zhang2025b} measured an angular separation of $1.489''\pm0.005''$ between HD 15337 and its companion at a position angle of  $232.42^{\circ} \pm0.5^{\circ}$ east of north. This places the companion both off of our detector and close to orthogonal to the dispersion direction of our observation. We also find, using \texttt{stpsf} \citep{stpsf2012, stpsf2014}, that the calculated encircled energy of a point-spread function (PSF) on NIRSpec with the F290LP filter and S1600A1 aperture is at 80\% between 0.183'' and 0.235'' (or 1.83 to 2.35 pixels) for NRS1 and 0.252'' and 0.322'' (or 2.52 to 3.22 pixels) for NRS2 from shortest to longest wavelength, respectively. Due to this, we do not expect that the stellar companion has leaked a significant amount of light into our observation.


To ensure consistency in our results, we performed two independent data reductions using the \texttt{ExoTiC-JEDI}\footnote{\hyperlink{https://github.com/Exo-TiC/ExoTiC-JEDI}{https://github.com/Exo-TiC/ExoTiC-JEDI}} \citep{jedi_alderson} and \texttt{Eureka!}\footnote{\hyperlink{https://github.com/kevin218/Eureka}{https://github.com/kevin218/Eureka}} \citep{eureka} pipelines. The use of two pipelines 
is also consistent with other NIRSpec/G395H reductions \citep[e.g.,][]{AdamsRedai_2025_gj357b,alam2024jwstcompassnearmidinfrared,alderson2024jwstcompassnirspecg395htransmission,Alderson_2025,Scarsdale_2024_175,Teske_2025_776c,Wallack2024}.

\subsection{Reduction 1: ExoTiC-JEDI} \label{sec:jedi}
The Exoplanet Timeseries Characterisation--JWST Extraction and Diagnostic Investigator (\texttt{ExoTiC-JEDI}) pipeline (\citealt{jedi_alderson}, v0.1) is designed to produce end-to-end extraction, reduction, and analysis of JWST time-series data from uncalibrated detector readouts 
through to light-curve fitting to produce planetary spectra. Throughout our reduction, the two detectors were treated separately in order to account for both instrument- and wavelength-dependent differences in the raw data. 

Stages 1 and 2 of \jedi both use a modified version of Stage 1 of the \texttt{jwst} pipeline (v1.15.1 and context map 1293) from \stsci \citep{Bushouse_2024}. For Stage 1, we use the \texttt{jwst} pipeline to perform saturation, bias drifting (RefPixStep), linearity, dark current, jump detection (with a rejection threshold of $15\sigma$), ramp fitting, and gain scaling. We also apply \\jedi custom bias subtraction (consisting of a median image of the first groups) and a custom group-level 1/\textit{f} noise destriping, which uses a second-order polynomial fit to the raw data and which masks out the trace PSF (identified via a $15\sigma$ threshold cut for x-pixels 606 to 2042). 

Our Stage 1 outputs are then used in Stage 2 to do \texttt{ExoTiC-JEDI}'s custom gain and red noise correction steps before producing 2D wavelength maps for the detector. We then replace any pixel with a  data quality flag of DO\_NOT\_USE (0),  SATURATED (1), JUMP\_DET (2), DEAD (10),  HOT (11), LOW\_QE (13), or NO\_GAIN\_VALUE (19) with the median of the surrounding pixels.  Finally, we perform an additional column-by-column destriping to replace any remaining 1/\textit{f} noise by subtracting out the median of the unilluminated pixels in each column per integration. 
Up to spectral extraction, we reduce NRS1 and NRS2 independently following the same steps listed above.  

The first step in spectral extraction is choosing the aperture width around the center of the spectral trace. In computing the spectral extraction, we exclude the first 500 pixels in $x$ for NRS1 – as they do not contain any of the spectral trace for our observation - and the first five pixels in $x$ for NRS2.
\texttt{ExoTiC-JEDI} defines aperture size as a multiplication of the 
FWHM of the stellar trace. In order to determine the ideal aperture size for reduction, we tested values of 2 -- 9 $\times$ FWHM and calculated both the signal-to-noise ratio (SNR) and RMS of the residuals of the extracted white light curves with respect to a simple linear fit to the data. For this, we define SNR as the median flux for the out-of-transit points at each time divided by the errors in flux. 
For NRS1, the SNR began to plateau at an aperture size of 6 FWHM (or a median width of 8.76 pixels) and the RMS reached a minimum at 4 FWHM (or a median width of 6.32 pixels). However, the RMS at an aperture size of 6 is within 0.2\% of the RMS for an aperture of 4 in the pre-transit data, and about 0.8\% in the post-transit data. With this in mind, we choose an aperture of 6 FWHM around the trace for NRS1. For NRS2, an aperture of 4 FWHM (or a median width of 6.32 pixels) clearly resulted in both the highest SNR and the lowest RMS. Following other \jedi reductions, the stellar spectra were extracted 
on an intrapixel basis, defined as the fraction of the FWHM of the trace that falls on each pixel \citep[e.g.,][]{alderson2024jwstcompassnirspecg395htransmission, Alderson_2025}. 

We also do additional cosmic ray cleaning using the \tiberius \citep{Kirk_2017, Kirk_2021} Stage 1.2 cosmic cleaning routine to clean for outliers missed in \jedi Stage 1. In order to do this, \tiberius passes over the detector row by row to create a horizontal moving average with bins 5 pixels wide and identifies any pixels that are $\geq6\sigma$ away from the moving average. 
Each of these identified pixels was replaced with the BAD (0) flag from Stage (1) of the STScI JWST data reduction pipeline. This led to an additional 264,153 pixels ($\sim3\%$) masked for NRS1 and 286,105 ($\sim2.5\%$) for NRS2 spread across each of the 5500 time stamps.

\begin{figure*}
    \centering
    \includegraphics[width=1.1\linewidth]{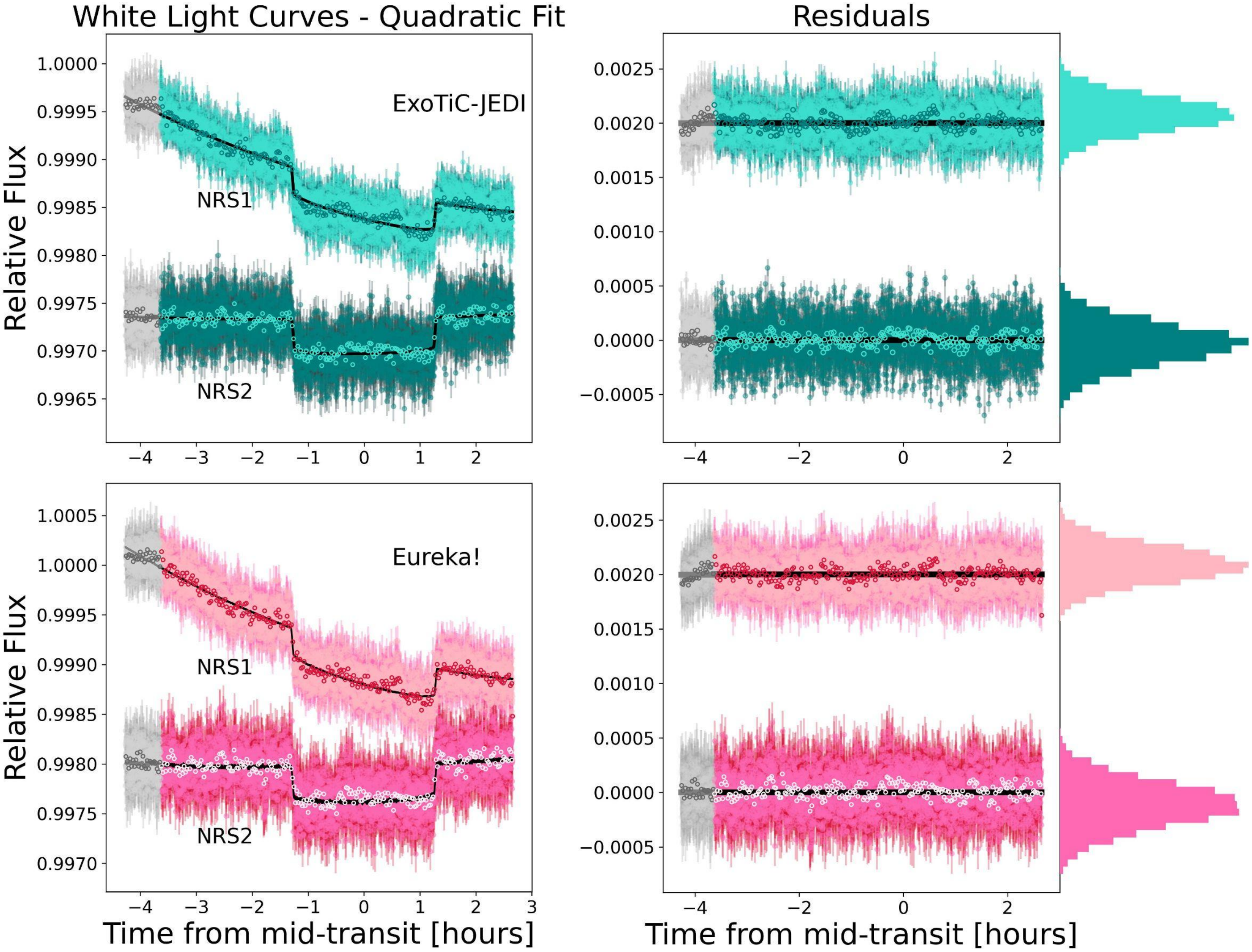}
    \caption{The white light curves with the results from \texttt{ExoTiC-JEDI} in the top row in teal and \texttt{Eureka!} in the bottom row in pink. For both reductions, we have trimmed out the initial 500 time stamps (shown in the plots above in gray), which we find to contain instrument settling. For the \texttt{Eureka!} reduction, we include the shifts in the x- and y-position of the trace in our model, which are not included in the \jedi modeling. In all plots, NRS1 is in the lighter color and NRS2 is in the darker color. The plots in the left column are the white light curves as well as the median best-fit quadratic light-curve model in black. The plots in the right column show the residuals of the data with respect to the model, with zero difference shown as a horizontal black line. Each plot had the data offset vertically for clarity. Binned versions of the white light curves are also shown in a darker color for NRS1 and a lighter color for NRS2 for both reductions. We attribute the slope in the NRS1 as well as the different shapes of the light curves to instrumental systematics and not astrophysical effects.}
    \label{fig:quadratic wlc}
\end{figure*}

\begin{figure*}[hbt!]
    \centering
    \includegraphics[width=1.1\linewidth]{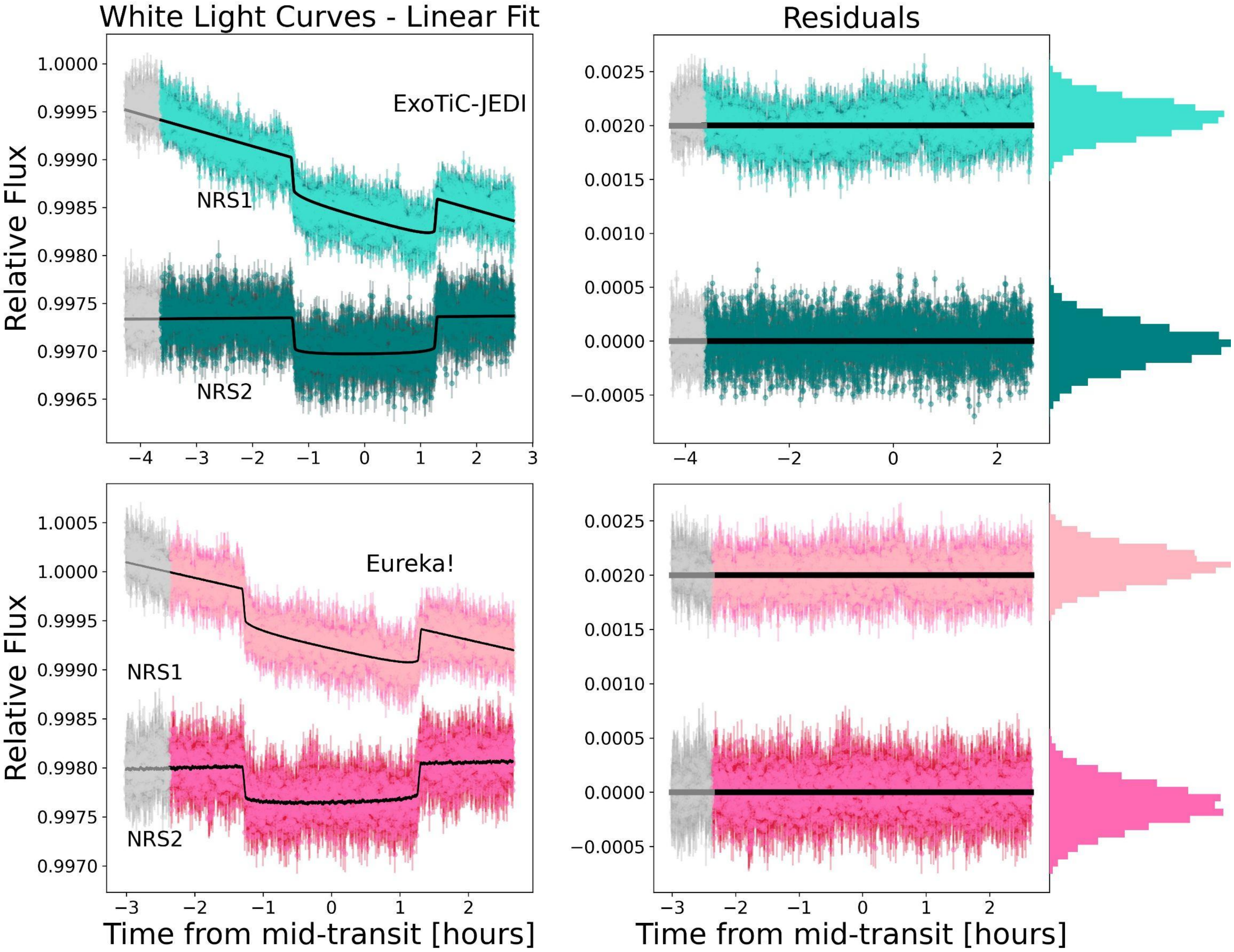}
    \caption{The same as Figure \ref{fig:quadratic wlc}, with the linear best-fit model shown in black instead of the quadratic model and without binning shown.}
    \label{fig:linear wlc}
\end{figure*}

The white light curve from NRS1 appears to have significant in-transit features (correlated astrophysical and/or instrumental noise), which are stronger than what we see in NRS2, as can be seen in Figures  \ref{fig:quadratic wlc} and \ref{fig:linear wlc}. In both detectors, there is also out-of-transit variability on similar timescales though not in phase. This is discussed in more detail in the Appendix \ref{sec:appendix-noise}.

\begin{figure*}
     \centering
     \includegraphics[width=\linewidth]{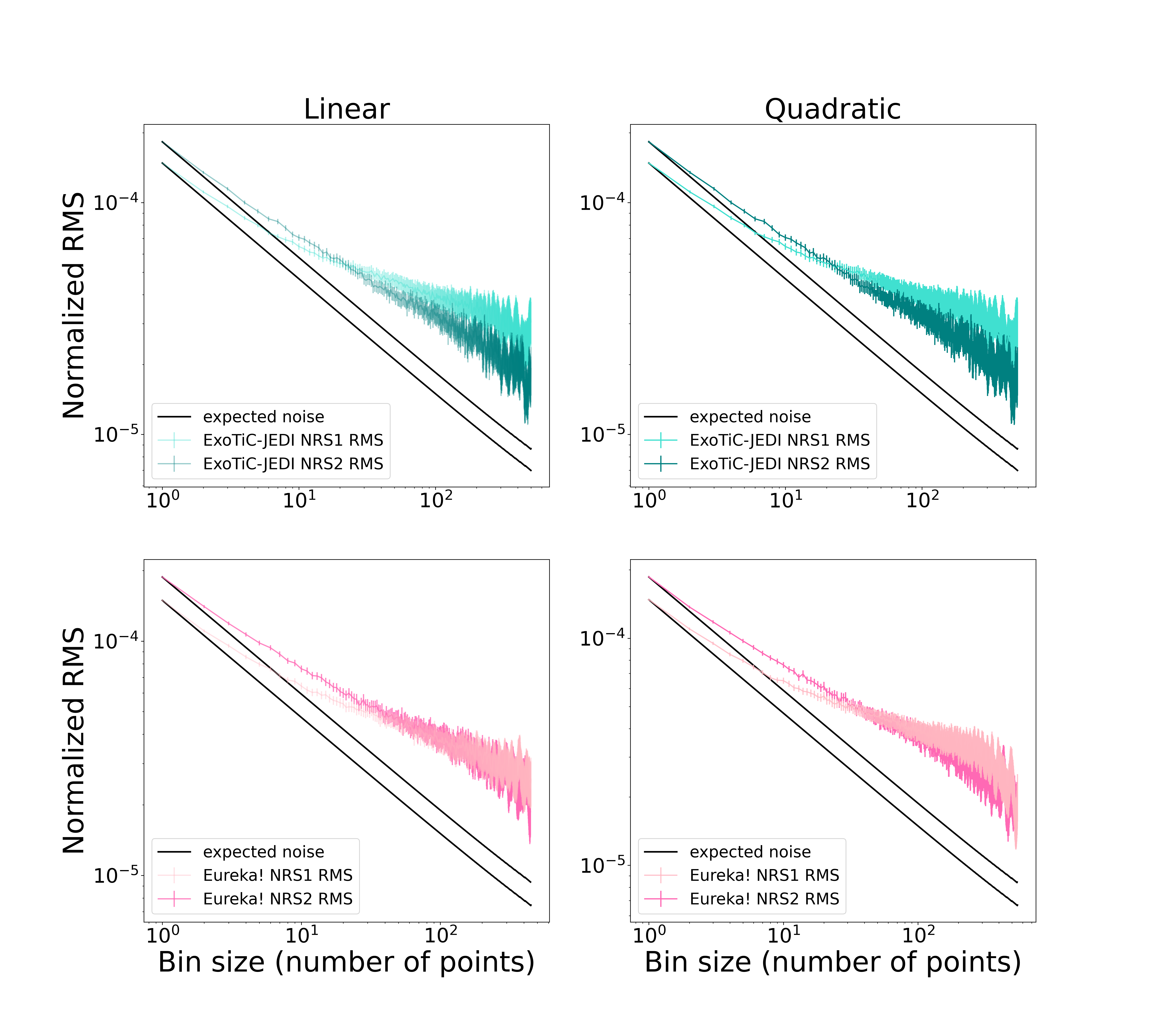}
     \caption{RMS of the white light-curve residuals as the bin size increases. The top row is from the \jedi reduction with NRS1 in the lighter turquoise and NRS2 in the darker teal. The bottom row shows the \texttt{Eureka!} reduction with NRS1 in lighter pink and NRS2 in darker pink. For all plots, the black line represents what we would expect from gaussian noise. The left column is from the linear systematics model in the white light curve and the right column is from the quadratic  systematics model.}
     \label{fig:rms}
 \end{figure*}

\subsection{Reduction 2: Eureka!} \label{sec:eureka}

We also perform a second, independent reduction of the observations 
to ensure the robustness of our derived spectrum. As we have done in other COMPASS papers (e.g., \citealt{alderson2024jwstcompassnirspecg395htransmission, Scarsdale_2024_175,alam2024jwstcompassnearmidinfrared, AdamsRedai_2025_gj357b}), we use \texttt{Eureka!} \citep{eureka} (v1.0) for this secondary reduction. In brief, \texttt{Eureka!} is an end-to-end pipeline for the reduction of JWST and Hubble Space Telescope observations. When applied to 
JWST observations, \texttt{Eureka!} acts as a wrapper around the \texttt{jwst} pipeline's first two stages. Here we use 
\texttt{jwst} v1.11.4 with context map jwst\_1293.pmap and the default parameters for Stage 1 and Stage 2, with the exception of (1) a group-level background subtraction employed by \texttt{Eureka!} to correct the 1/f noise; and (2) a jump detection threshold of 15$\sigma$. For Stage 3, we optimize the reduction parameters in a similar manner to what we have done in other COMPASS papers \citep[e.g.,][]{Wallack2024, Teske_2025_776c}
. Specifically, we consider half-widths of 4-8 pixels for trace extraction, in steps of 1 pixel; background apertures of 8-11 pixels, in steps of 1 pixel; sigma thresholds of 10 or 60 for the outlier rejection during the optimal extraction; and either an additional full-frame or column-by-column background subtraction. We select the version that minimizes the median absolute deviation in the light curves, for NRS1 and NRS2 separately. We elect to test different values for those parameters because from previous analyses, these parameters can most alter the light curves. However, \texttt{Eureka!} also allows for other parameters to be altered, such as parameters that control the construction of the spatial profile (including fitting type, polynomial degrees, and outlier rejection thresholds) and sigma thresholds for outlier rejection during background subtraction. We found that fixing or fitting those parameters to the default values in \texttt{Eureka!} provided consistent results, so we opt for the default values. The version of the reduction that minimizes the median absolute deviation (MAD) is a 5 pixel trace extraction half-width and a background region beginning 9 pixels from the trace center for NRS1, and a 4 pixel extraction half-width and 8 pixel background for NRS2. The MAD-minimizing reduction for both detectors utilized an additional column-by-column background subtraction and a 10$\sigma$ outlier rejection for the optimal extraction. With these reduction versions, we extract the white light curves from 2.863–3.714 μm for NRS1 and 3.812–5.082 μm for NRS2.

The noise features mentioned in Section \ref{sec:jedi} are present and comparable in both the \jedi and \texttt{Eureka!} reductions. The binned residuals in Figure \ref{fig:quadratic wlc} show that the two reductions have consistent deviation of the residuals from the median fit between the two detectors.

\section{White Light-Curve Fitting} \label{sec:wlcfit}

We perform white light-curve fitting for both a quadratic (Figure \ref{fig:quadratic wlc}) and linear (Figure \ref{fig:linear wlc}) systematic models. 
We fit the white light curves of NRS1 and NRS2 separately, as there are likely instrument systematics that differ between the two detectors --- such as a higher dark signal in NRS1 and a higher total noise in NRS2 \citep{Birkmann22}, an instrumental slope seen in the white light curve of NRS1 \citep[eg.,][]{espinoza}, and higher rate of charge migration and residual nonlinearity in NRS1 \citep{alam_2026} --- and use this fit to determine the planetary parameters. We also fit the spectroscopic light curves across the NIRSpec/G395H wavelength range, which is discussed in more detail in Section \ref{sec:spec}
, in order to obtain our transmission spectrum.
The root mean square (RMS) of the residuals for both the \jedi and \texttt{Eureka!} reductions are shown in Figure \ref{fig:rms} as a function of the binning size. 






\begin{table*}[]
\centering
\caption{Priors and Posteriors for the \jedi Linear and Quadratic White Light-curve Fits.}
\begin{tabular}{c|c|c}
                     & \multicolumn{2}{c}{\textbf{\texttt{ExoTiC-JEDI}}}\\\hline
 & Priors&Initialization Value\\ \hline
 $R_p/R_*$& $\mathcal{N}(0.01898, 0.005)$&-- \\
 Eccentricity, $e$& $\mathcal{N}(0.058, 0.03)$\footnote{Range: (0, 1)}&-- \\
 Inclination (deg)& $\mathcal{U}(88, 90)$&$89.3$ \\
 $T_0$ (BJD)&  $\mathcal{U}(0.15, 0.2)$&-- \\
 $a/R_*$&  $\mathcal{U}(10, 20)$&13.11 \\
 Argument of Periastron, $\omega$ (deg)& $\mathcal{U}(0.0, \pi)$&$\pi/2$ \\ \hline 

                    
 \end{tabular}

 \label{tab:priors}
 \end{table*}

\subsection{\jedi}
For the \texttt{ExoTiC-JEDI} light curves, our first pass at fitting is to consider both a simple linear slope to model the overall shape 
of the time-series data as well as a transit model created using \texttt{batman} v2.5.3 \citep{batman}. The linear model has the form 
\begin{equation}
\label{eq:jedi lin}
    S = p_1 + (p_2\times T)
\end{equation}
where $p_N$ is a free parameter and $T$ is the array of times. As mentioned in Section \ref{sec:jedi}, we see a strong slope in the white light curve of NRS1  
in addition to other features in the white light curves of both NRS1 and NRS2. This slope has been seen in many other NIRSpec/G395H observations \citep[e.g.,][]{Moran_2023, AdamsRedai_2025_gj357b, wallack_402c}, and is believed to be an instrumental effect, possibly what has been described by \citet{alam_2026}. The other shapes we see in the white light curves, however, 
warranted more careful consideration, 
as described in the Appendix \ref{sec:appendix-noise}. As the noise is not coherent between NRS1 and NRS2 --- and is therefore likely instrumental and not astrophysical --- we continue with fitting our white light curves. 
\begin{table*}
\caption{Best-fit Planetary Parameters from the Linear White Light-curve Fitting.}
\centering
\begin{tabular}{c|c|c}
                     & \multicolumn{2}{c}{\textbf{\texttt{ExoTiC-JEDI}}}\\\hline\hline
 & NRS1&NRS2\\\hline
 $R_p/R_*$& $0.01995\pm0.00012$&$0.01911\pm0.00014$\\
 Eccentricity (e)& $0.059\pm0.028$&$0.058\pm0.028$\\
 Inclination (deg)& $89.18\pm0.55$&$89.13\pm0.56$\\
 $T_0$ (BJD - 60142)&  $0.14151\pm0.00011$& $0.14180\pm0.00014$\\
 $a/R_*$&  $13.37\pm0.49$&$13.45\pm0.49$\\
 Argument of periastron, $\omega$ (deg)& $87.94\pm53.13$&$89.82\pm52.32$\\ \hline \hline

                     & \multicolumn{2}{c}{\textbf{\texttt{Eureka!}}}\\ \hline 
                    
 & NRS1&NRS2\\\hline
 $R_p/R_*$& $0.01994\pm0.00012$&$0.01904\pm0.00016$\\
 Eccentricity& $0.058$ &$0.058$\\
 Inclination (deg)&  $89.68\pm0.94$&$89.47\pm1.11$\\
 $T_0$ (BJD - 60142)&
$0.14164\pm0.00011$&$0.14185\pm0.00013$\\
 $a/R_*$&  $13.33\pm0.48$&$13.35\pm0.65$\\
 Argument of periastron, $\omega$ (deg)& 71.62&71.62\\ \hline
 \end{tabular}

\textbf{Note.} The reported parameters are the median fit value and the errors are one standard deviation away from the median, with the exception of the \texttt{Eureka!} $e$ and $\omega$ -- which was fixed to the planetary eccentricity value reported by \citet{Rosário2024}.

 \label{tab:parameters lin}
 \end{table*}

\begin{figure}
\centering

  \includegraphics[width=0.5\textwidth]{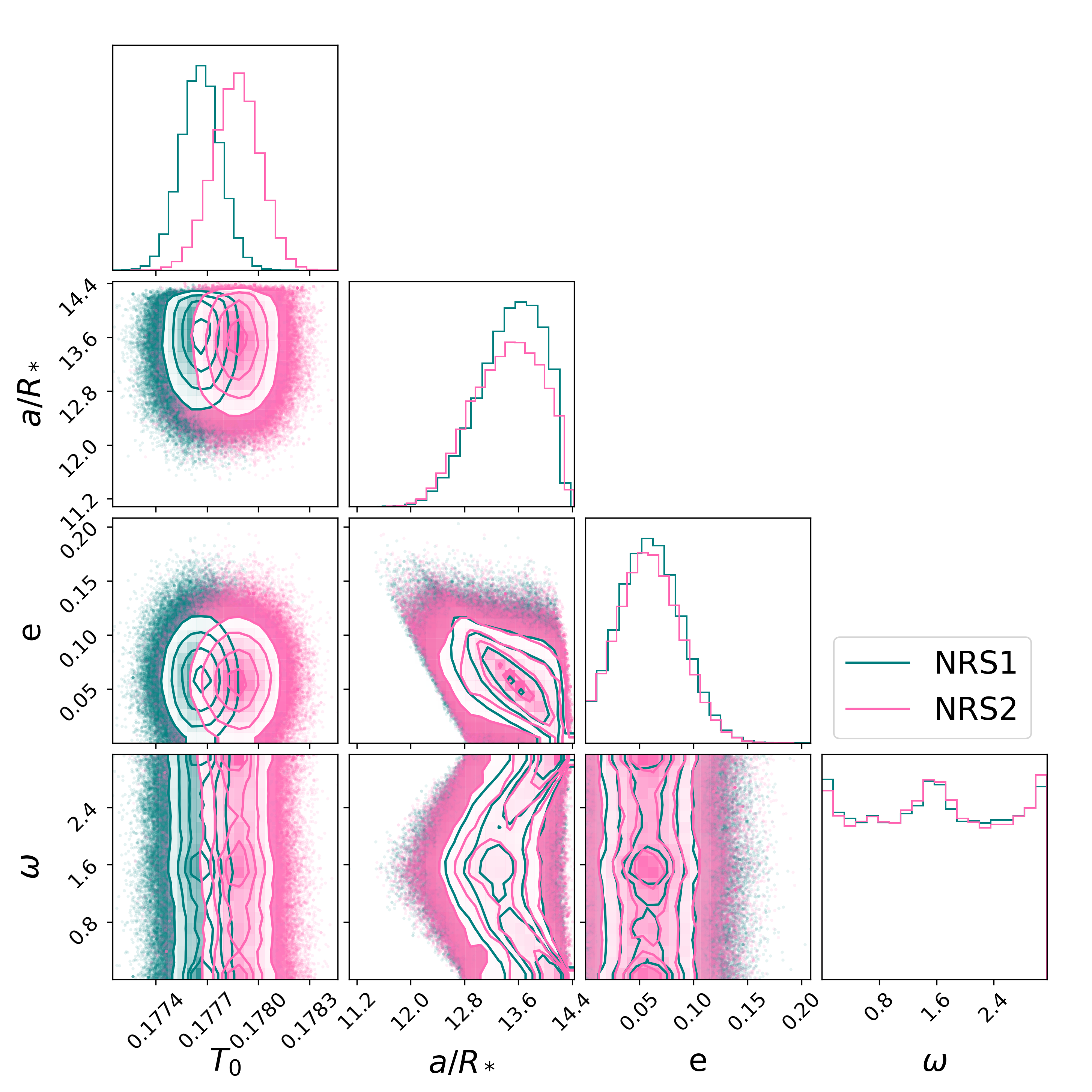}%

\caption{Corner plot of the sampled posteriors for the quadratic systematics model for \jedi with the median best-fit value provided. NRS1 is shown in teal and NRS2 in pink.}
\label{fig:params quad}
\end{figure}

We fit for the parameters of 
planetary radius as a function of stellar radius ($R_p/R_*$), the time of mid-transit ($T_0$), the semi-major axis of the orbit ($a/R_*$), the orbital inclination ($i$), the eccentricity of the planet ($e$), and the argument of periastron ($\omega$) while keeping period ($P$) fixed. 
We place a normal prior on $R_p/R_*$, uniform priors on $t_0, a/R_*, i$, and $\omega$, and a truncated normal prior on $e$ – each of which is taken from the parameters and uncertainties reported by \citet{Rosário2024}, and are detailed in Table \ref{tab:priors}. 
Although we would not necessarily expect the white light curve to contain more information about eccentricity and the argument of periastron, we placed priors on these values based on the error bars of \citet{Rosário2024} to ensure that we are accounting for uncertainties in the reported values. 
Figure \ref{fig:params quad} also shows that $e$ and $\omega$ are correlated with $a/R_*$, further motivating our decision to fit for these values.
Our observations essentially do not constrain $e$ or $\omega$, as our fit for $e$ essentially reproduces the prior from Table \ref{tab:priors} and provides no constraint on $\omega$. We also find that fitting for these parameters does not provide a substantially different spectrum from our \texttt{Eureka!} reduction, which fixes both $e$ and $\omega$ to literature values.

 \begin{table*}[]
\centering
\caption{Best-fit Planetary Parameters Similar to Table \ref{tab:parameters lin}, but from the Quadratic White Light-curve Fitting.}
\begin{tabular}{c|c|c}
                     & \multicolumn{2}{c}{\textbf{\texttt{ExoTiC-JEDI}}}\\\hline\hline
 & NRS1&NRS2\\\hline
 $R_p/R_*$& $0.01755\pm0.00016$&$0.01864\pm0.00019$\\
 Eccentricity& $0.060\pm0.028$&$0.059\pm0.028$\\
 Inclination (deg)& $89.39\pm0.49$&$89.18\pm0.56$\\
 $T_0$ (BJD - 60142)&  $0.14172\pm0.00012$&$0.14186\pm0.00014$\\
 $a/R_*$&  $13.53\pm0.46$&$13.47\pm0.50$\\
 Argument of periastron, $\omega$ (deg)& $89.71\pm52.42$&$90.13\pm52.20$\\ \hline \hline

                     & \multicolumn{2}{c}{\texttt{\textbf{Eureka!}}}\\ \hline 
                    
 & NRS1&NRS2\\\hline
 $R_p/R_*$& $0.01754\pm0.00016$&$0.01887\pm0.00020$\\
 Eccentricity&  0.058&0.058\\
 Inclination (deg)&  $89.82\pm0.78$&$89.44\pm1.05$\\
 $T_0$ (BJD - 60142)&  $0.14176\pm0.00012$&$0.14188\pm0.00013$\\
 $a/R_*$&  $13.41\pm0.30$&$13.37\pm0.61$\\
 Argument of periastron, $\omega$ (deg)& 71.62&71.62\\ \hline
 \end{tabular}
 
 \textbf{Note.} We once again fix $e$ and $\omega$  for the \texttt{Eureka!} reduction to the value of \citet{Rosário2024}.
 \label{tab:quad parameters}
 \end{table*}

We hold the stellar limb darkening coefficients constant to values calculated with \texttt{ExoTiC-LD} \citep{Grant2024} using the quadratic limb darkening law and Set One of the MPS-ATLAS stellar models \citep{kostogryz2023mps} with stellar metallicity ([Fe/H]), gravity ($log(g)$), and effective temperature ($T_{eff}$) from \citet{Rosário2024}  (as listed in Table \ref{tab:properties}). 
We perform Markov Chain Monte Carlo  (MCMC) fitting using the package \texttt{emcee} in order to obtain the transit models \citep{emcee}. We run 100 chains with 100,000 steps each and discard the first 1,000 steps of each chain as burn-in. We also take only every tenth step, leading to a total of 990,000 samples. We acknowledge that the ratio of burn-in to steps is relatively low; however, the best fit values and resulting transmission spectrum are not significantly different if we increase the number of burn-in. 
\begin{figure*}
    \centering
    \includegraphics[width=\linewidth]{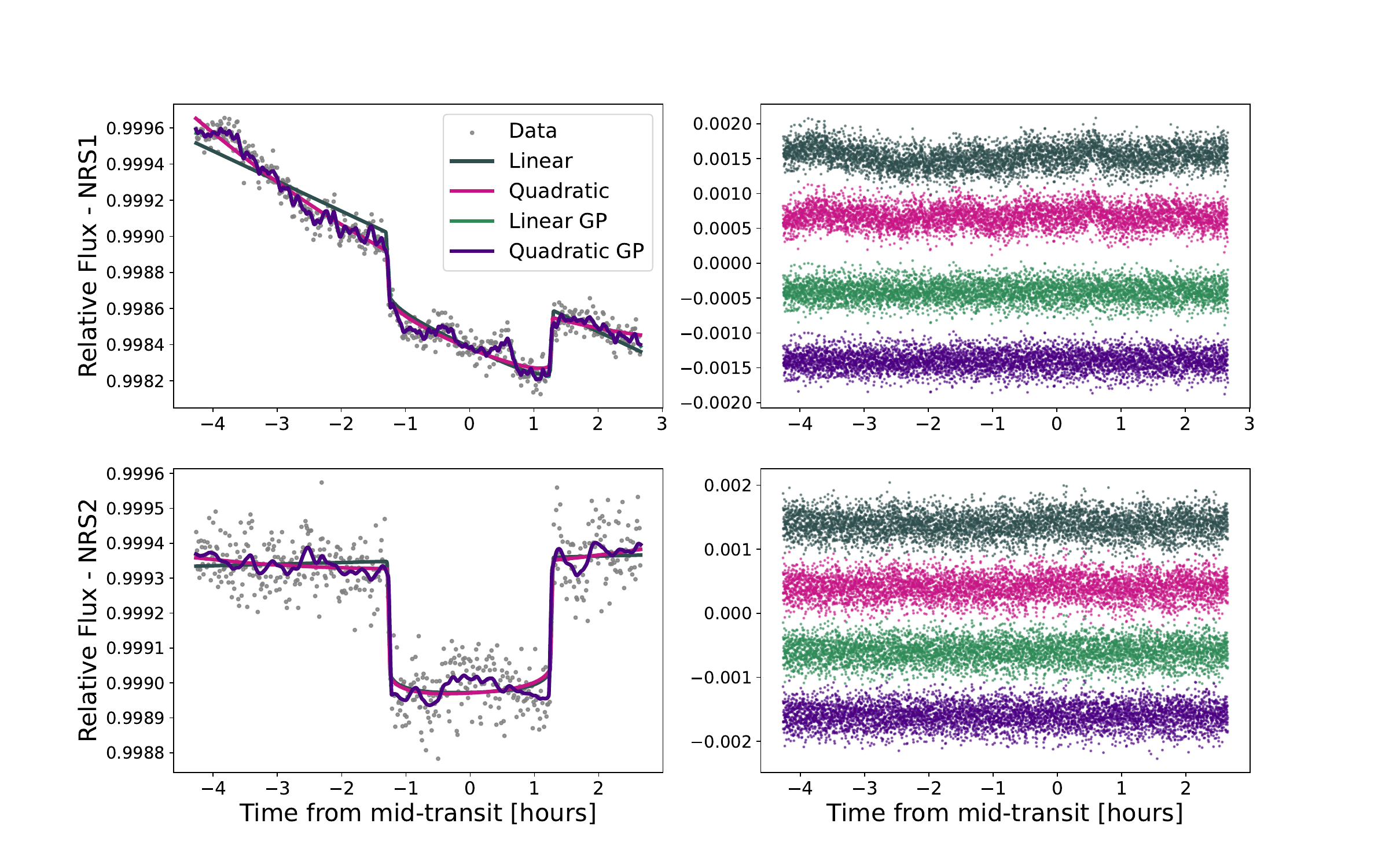}
    \caption{White light curve models for NRS1 (top left) and NRS2 (bottom left) for the \jedi reduction. The linear model is shown in dark teal for both NRS1 and NRS2 with the quadratic model plotted in pink, the model using a Gaussian Process (GP) with a linear systematics model in green, and a GP with a quadratic systematics model in purple. The right panels show the residuals for each of the 4 models on the left, again with NRS1 on top and NRS2 on the bottom with the linear baseline model in dark teal, the quadratic baseline model in pink, the GP model with a linear systematics model in green, and the GP model with a quadratic systematics model in purple.}
    \label{fig:all_models}
\end{figure*}
In fitting, it becomes visually clear that the slope in the white light curve of NRS1 is more complex than a simple linear slope, as seen in Figure \ref{fig:all_models}.
To account for this, we fit in much the same way as above, but additionally consider a second-order term in time of the form 
\begin{equation}
\label{eq:jedi quad}
    S = p_1+(p_2\times T) + (p_3\times T^2)
\end{equation} 
where, again, $p_N$ are free parameters and $T$ is the time-series array. We also, again, additionally fit for the transit using \texttt{batman} v2.5.3 \citep{batman}. 
The results for the quadratic fit are shown in Figure \ref{fig:quadratic wlc} and the linear fits are shown in Figure \ref{fig:linear wlc}. The quadratic fit appears to match the data better. This is supported by both the reduced $\chi^2$ (1.601 vs. 1.791 for NRS1 and 1.329 versus 1.333 for NRS2 for the quadratic and linear fits, respectively) and $\Delta BIC$ (-1035.5 for NRS1 and -13.0 for NRS2). 
In this case, $\Delta BIC$ is defined as $BIC_{quadratic} - BIC_{linear}$ and, for both the quadratic and linear fit, $BIC = \chi^2+k\times ln(n)$ \citep{Schwarz} where $\chi^2$ is the chi-squared of the transit model applied to the white light curve, $k$ is the number of free parameters (15 for quadratic and 14 for linear), and $n$ is the number of data points (5500 for NRS1 and 5499 for NRS2, as there is a masked-out point in the white light curve for NRS2 that is not masked for NRS1). As the number of free parameters is higher for the quadratic than the linear fit, it is possible that this is driving the high value of $\Delta BIC$ while the $\chi^2$ values are relatively similar.
However, since the difference in our retrieved values for $R_p/R_*$ is statistically significant --- as we can see in Tables \ref{tab:parameters lin} and \ref{tab:quad parameters} ---  we decide to run models and create spectra for both the linear and quadratic forms, and we will make final comments on planetary and atmospheric properties based on both.

\begin{figure*}
    \centering
    \includegraphics[width=\linewidth]{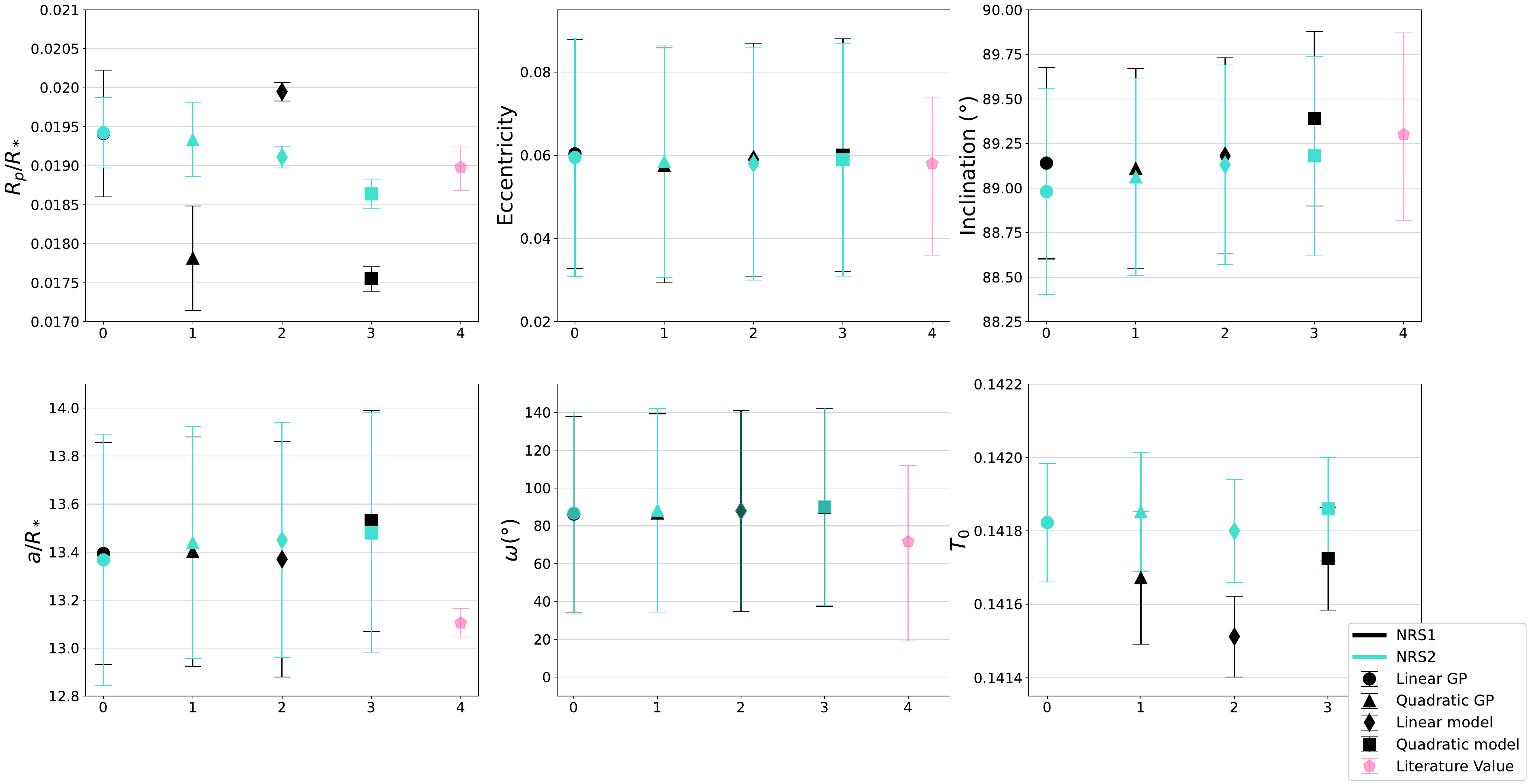}
    \caption{All best fit planetary parameters plotted together for NRS1 and NRS2 with the linear and quadratic out-of-transit baseline models, as well as both of the GP models. The values for NRS1 and NRS2 are plotted at the same x-value with NRS1 in black and NRS2 in turquoise. The linear GP model is plotted as a circle, the quadratic GP model as a triangle, the linear model as a diamond, the quadratic model as a square, and the literature value as a pink pentagon.}
    \label{fig:params_all_gp}
\end{figure*}

We additionally test Gaussian Process (GP) models with both a linear and a quadratic systematics model for the \jedi NRS1 and NRS2 white light curves in order to account for the bumps in our data. The best-fit GP models are shown in Figure \ref{fig:all_models} and the median planetary parameters are reported in Table \ref{tab:GP_params} and shown in Figure \ref{fig:params_all_gp}. Each of these values agree with the previously reported planetary parameters of the corresponding baseline model (i.e. quadratic systematics model with GP compared with our initial quadratic model) apart from $R_p/R_*$ for the quadratic with GP model of NRS2, which is just over 1$\sigma$ discrepant from the value previously reported from our quadratic baseline model.  
As accounting for the bumps in the white light curve does not significantly change the median planetary parameters, and therefore is unlikely to change the spectrum, we continue our modeling only with the linear and quadratic out-of-transit models. 
\begin{table*}[]
    \centering
    \caption{Median Planetary Parameters from the GP Models with Both the Linear and Quadratic Out-of-transit Systematics Models for the \jedi reduction.}
    \begin{tabular}{l|cl}
                     \multicolumn{3}{c}{\textbf{\texttt{ExoTic-JEDI GP}}}\\ \hline\hline
 & \multicolumn{2}{c}{\textbf{NRS1}}\\ \hline
 & \textbf{ Linear GP}& \textbf{Quadratic GP}\\ \hline
 $R_p/R_*$& $0.01942\pm0.00045$& $0.01782\pm0.00067$\\
 Eccentricity& $0.0595\pm0.0287$& $0.0576\pm0.0282$\\
 Inclination (deg)&$88.98\pm0.58$& $89.11\pm0.56$\\
 $T_0$ (BJD - 60142)&$0.14162\pm0.00016$& $0.14167\pm0.00018$\\
 $a/R_*$&$13.37\pm0.52$& $13.40\pm0.48$\\
 Argument of periastron, $\omega$ (deg)& $86.78\pm53.39$& $86.84\pm52.46$\\\hline \hline
 & \multicolumn{2}{c}{\textbf{NRS2}}\\ \hline

                     & \textbf{Linear GP}& \textbf{Quadratic GP}\\ \hline
 $R_p/R_*$& $0.01952\pm0.00054$& $0.01934\pm0.00048$\\
 Eccentricity& $0.062\pm0.028$& $0.059\pm0.028$\\
 Inclination (deg)& $88.98\pm0.58$& $89.06\pm0.55$\\
 $T_0$(BJD - 60142)&$0.14193\pm0.00017$& $0.14182\pm0.00016$\\
 $a/R_*$&$13.35\pm0.50$& $13.44\pm0.48$\\
 Argument of periastron, $\omega$ (deg)&$80.91\pm53.26$& $88.28\pm53.80$\end{tabular}
 
 \label{tab:GP_params}
 \end{table*}

We also note that the best-fit $T_0$ values of our \jedi reduction for the linear model have a greater than 1$\sigma$ difference between NRS1 and NRS2 and close to a 1$\sigma$ difference for the \texttt{Eureka!} reduction. This is something that has been reported in other observations with JWST NIRSpec/G395H, e.g. \citealt{Wallack2024}, who 
determined that this is likely due to correlated noise in the data. As we see a significant amount of noise in our white light curves that the linear model does not account for, it is not unexpected that we would also see discrepancies in our best-fit values for $T_0$ in NRS1 and NRS2 as well. Additionally, the $T_0$ values for both our \jedi linear and quadratic GP models for NRS1 and NRS2 agree with each other, lending more weight to our values of $T_0$ being affected by the noise in our white light curves.


\subsection{\texttt{Eureka!}}
We fit the \texttt{Eureka!} white light curves using a combination of an astrophysical model using \texttt{BATMAN} \citep{batman}, a systematic noise model, and an additional error term added in quadrature with the measurement errors. For the astrophysical parameters, we fix the limb darkening coefficients to the values computed using the quadratic limb darkening law with Set One of the MPS-ATLAS models with {\tt ExoTiC-LD} \citep{Grant2024} using the stellar parameters reported in Table~\ref{tab:properties}. For the white light curves, we fit for the $i$, $a/R_{\star}$, $T_{0}$, and $R_{p}/R_{\star}$, fixing the eccentricity, $\omega$, and period to the values in Table~\ref{tab:properties}. We try two different systematic noise models: a linear one of the form 
\begin{equation}
S= p_{1} + (p_{2}\times T) + (p_{3}\times X) + (p_{4}\times Y) 
\label{eq:eureka lin}
\end{equation}
and a quadratic one of the form
\begin{equation}
S= p_{1} + (p_{2}\times T) + (p_{2}\times T^{2}) + (p_{3}\times X) + (p_{4}\times Y) 
\label{eq:eureka quad}
\end{equation}
where $p_{N}$ are free parameters, $T$ is the array of times, and $X$ and $Y$ are arrays of the positions of the trace on the detector calculated in Stage 3 of \texttt{Eureka!}. We use the results from a Levenberg–Marquardt minimization of our combined astrophysical and instrumental noise model to obtain initial best-fit values. We then initialize at these best-fit values a number of walkers equal to 3$\times$ the number of free parameters for the Markov Chain Monte Carlo sampler {\tt emcee} \citep{Foreman-Mackey2013}. We discard the initial 50,000 steps as burn-in and run a 50,000 step production run.



Our resulting parameters for both reductions from the linear fits are presented in Table \ref{tab:parameters lin} and those from the quadratic fits in Table \ref{tab:quad parameters}. 
Our best-fit values for $R_p/R_*$ for NRS1 for all fitting methods – both the linear and quadratic fits for both \jedi and \texttt{Eureka!} – are not in agreement with those reported by \citet{Rosário2024}. For the linear model, we find a best-fit of $0.01995\pm0.00012$ for NRS1 and $0.01911\pm0.00014$ for NRS2 for \jedi as well as $0.01994\pm0.00012$ for NRS1 and $0.01904\pm0.00016$ for NRS2 for the \texttt{Eureka!} reduction. We also find best-fit values for the quadratic model of $0.01755\pm0.00016$ for NRS1 and $0.01864\pm0.00019$ for NRS2 for \jedi as well as $0.01754\pm0.00016$ for NRS1 and $0.01887\pm0.00020$ for NRS2 quadratic for \texttt{Eureka!}, while \citet{Rosário2024} report a value of $0.01898^{+0.00030}_{-0.00026}$. The linear model, especially for NRS1, has a flux value just prior to ingress that is higher relative to the flux during transit than the quadratic model, as seen in Figure \ref{fig:all_models}. This leads to a higher overall value for $(R_p/R_*)^2$, and is a direct result of how well the model represents the data. 
As these values are not consistent with either each other or the literature value, we continue to investigate both fitting schemes. 
Aside from $R_p/R_*$, 
all of our fit parameters agree with those reported by \citet{Rosário2024} within error ($e$ and $\omega$ for \texttt{Eureka!} were fixed to the median values reported by \citet{Rosário2024} instead of fit as free parameters).

\begin{figure*}
\centering

\subfloat{%
  \includegraphics[width=0.9\textwidth]{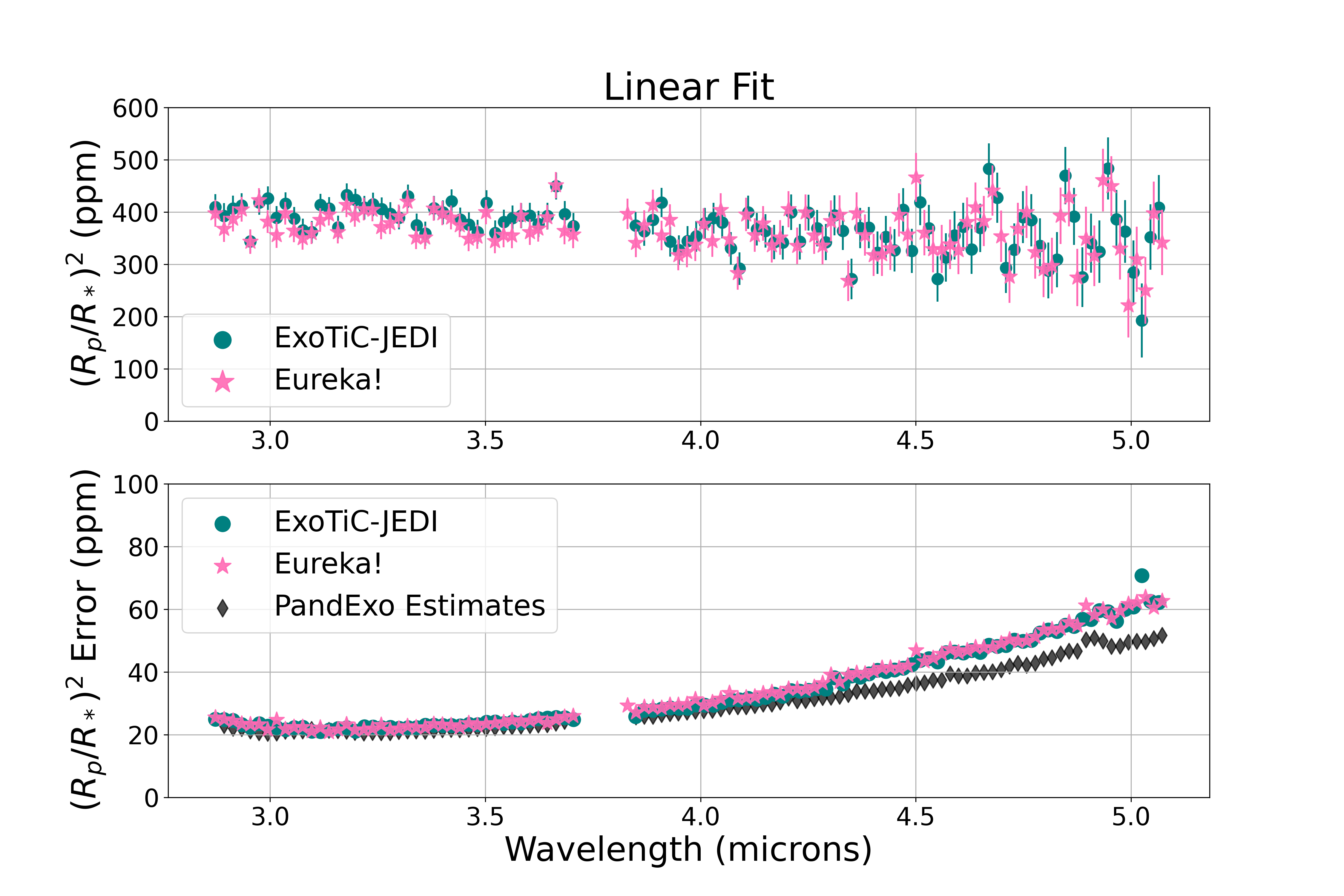}%
  \put(-455, 285){\large \textbf{(a)}}%
  \label{fig:lin_spec}
}\hfill
\subfloat{%
  \includegraphics[width=0.9\textwidth]{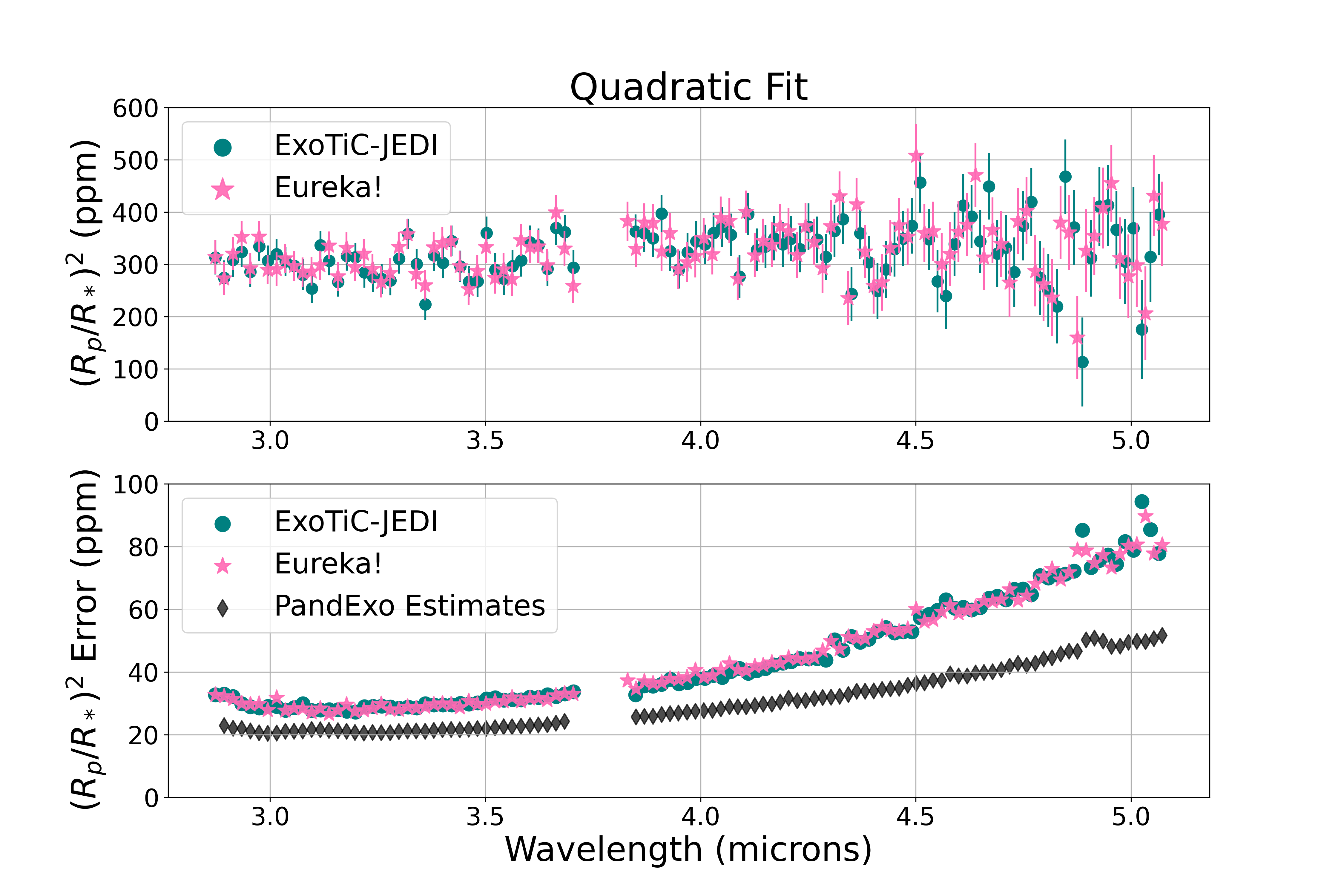}%
  \put(-455, 285){\large \textbf{(b)}}%
  \label{fig:quad_spec}
}

\caption{The transmission spectrum for both the \texttt{ExoTiC-JEDI} (in teal) and \texttt{Eureka!} (in pink) reductions. Both  (a) and (b) have the spectrum on top and the errors on the bottom with the predicted errors from \texttt{PandExo} in black diamonds. Resulting spectra are from (a) the linear white light curve fits and (b) the quadratic fits, both in ppm. There is good agreement between the \texttt{ExoTiC-JEDI} and \texttt{Eureka!} spectra for both fitting regimes. The linear fit results in a slightly higher overall value for $(R_p/R_*)^2$ in NRS1 as well as lower errors for both NRS1 and NRS2. Both of these are a direct result of how the two models fit the data.}
\label{fig:specs}

\end{figure*}

\section{Transmission Spectrum} \label{sec:spec}

We extract the transmission spectrum – the transit depth $(R_p/R_*)^2$ as a function of wavelength – by applying the systematics model as described in Section \ref{sec:wlcfit} to the spectroscopic light curves.

We model the spectroscopic light curves in the same way as the white light curves. For the spectroscopic light curves, however, we fix the eccentricity, inclination, transit time $T_0$, $a/R_*$, and $\omega$ for both the \texttt{Eureka!} and \jedi reductions and additionally fix the limb darkening coefficients in the the \texttt{Eureka!} fitting while allowing them to vary in the \jedi fitting. For both, we allow $R_p/R_*$  and all of the systematics model parameters (as seen in Equations \ref{eq:jedi lin}, \ref{eq:jedi quad}, \ref{eq:eureka lin}, and \ref{eq:eureka quad}) to vary. The spectroscopic light curves are also binned into 30 pixel wide bins.


Our final transmission spectrum from 2.87 to 5.14~$\mu m$ for a linear systematics model is shown in Figure \ref{fig:lin_spec} and the spectrum from the quadratic systematics model in Figure \ref{fig:quad_spec}. 
The spectra resulting from both the \texttt{ExoTiC-JEDI} and the \texttt{Eureka!} reductions are comparable to each other within both fitting regimes. As noted in Section \ref{sec:wlcfit}, although we fit for eccentricity and the argument of periastron for the \jedi reduction, we obtain an incredibly similar spectrum to that for the \texttt{Eureka!} reduction, which fixed these values. The overall structure of the two reductions is the same, and the errors are in good agreement with each other. We achieved minimum errors of 21.1 ppm and 27.2 ppm for \texttt{ExoTiC-JEDI} reductions and 20.9 ppm and 26.6 ppm for the \texttt{Eureka!} reductions with linear and quadratic fits, respectively. We compared these with errors calculated using \texttt{PandExo} \citep{pandexo}, as shown in both panels of Figure \ref{fig:specs}. In all cases, our errors are slightly higher than what \texttt{PandExo} predicts, as was seen in other COMPASS papers \citep{alderson2024jwstcompassnirspecg395htransmission, Alderson_2025, Scarsdale_2024_175, alam2024jwstcompassnearmidinfrared, Teske_2025_776c, AdamsRedai_2025_gj357b, meech_260b, wallack_402c}. We report the median factor by which our errors are higher than the \texttt{PandExo} errors in Table \ref{tab:errs}.

\begin{figure*}
    \centering
    \includegraphics[width=0.8\linewidth]{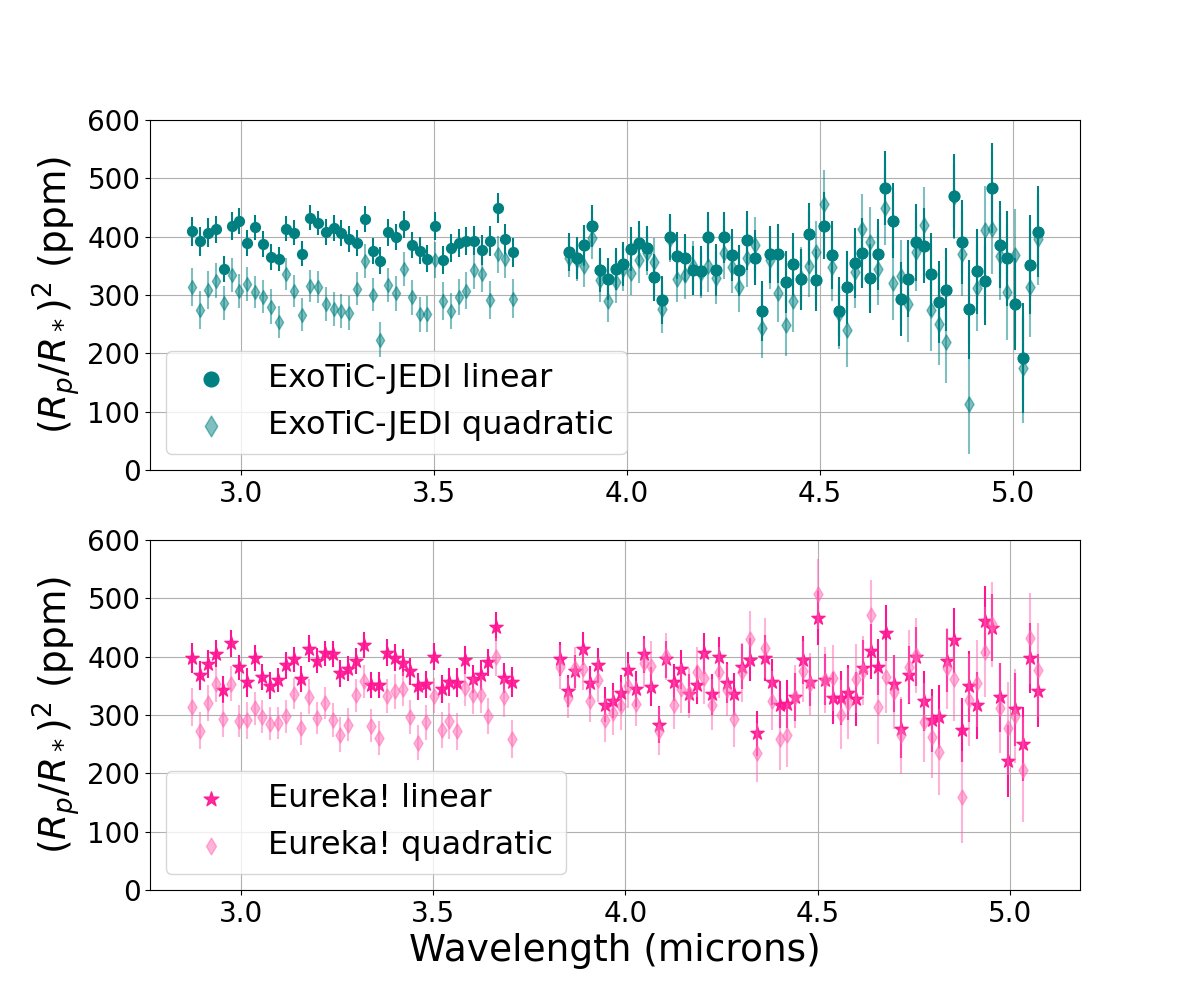}
    \caption{The transmission spectra shown in Figure \ref{fig:specs} for the  \jedi (top panel) and \texttt{Eureka!} (bottom panel) reductions with the spectrum from the linear light-curve fit in teal circles for \jedi and pink stars for \texttt{Eureka!} and the quadratic light curve fit in transparent teal diamonds for \jedi and transparent pink diamonds for \texttt{Eureka!}}
    \label{fig:all spectra}
\end{figure*}

There are a few primary differences between the linear and quadratic transmission spectra (both of which can be seen in Figure \ref{fig:all spectra}): the quadratic fit results in a lower overall value of $(R_p/R_*)^2$ for NRS1 ($\sim398$ ppm and $\sim308$ ppm for the linear and quadratic models, respectively) as well as higher overall errors for both NRS1 and NRS2 ($\sim30$ ppm and $\sim53$ ppm for the quadratic models of NRS1 and NRS2, respectively, and $\sim23$ ppm and $\sim41$ ppm for the linear models of NRS1 and NRS2, respectively). These differences are consistent between the two reductions. 
We discuss the difference in the values of $R_p/R_*$ resulting from the two systematic models in Section \ref{sec:wlcfit}, and again this is likely due to the higher flux value prior to ingress in NRS1 relative to the flux in-transit for the linear model compared to the quadratic model.
The increase in the errors may be due to the presence of an additional property to be fit in the model -- in this case, the curvature of the white light curves. 

\begin{table}[]
\centering
\caption{The Median Values by Which Our Errors are Higher than the Errors Simulated by \texttt{PandExo} for Both the \texttt{ExoTiC-JEDI} and \texttt{Eureka!} Reductions, as Well as Both the Linear and Quadratic Reductions.}
\label{tab:errs}
\begin{tabular}{l|c}
                     & \textbf{\texttt{ExoTic-JEDI (L/Q)}}\\ \hline
 & Median Error Factor\\ \hline
 NRS1& 1.06/1.38\\
 NRS2& 1.17/1.52\\
 Full range& 1.09/1.41\\ \hline \hline

                     & \textbf{\texttt{Eureka! (L/Q)}}\\ \hline                    
 & Median Error Factor\\ \hline
 NRS1& 1.06/1.37\\
 NRS2& 1.18/1.52\\
 Full range& 1.11/1.43\\ 
 \end{tabular}

 \end{table}






\section{Feature Detection} \label{sec:feature}

\begin{figure*}
    \centering
    \includegraphics[width=\linewidth]{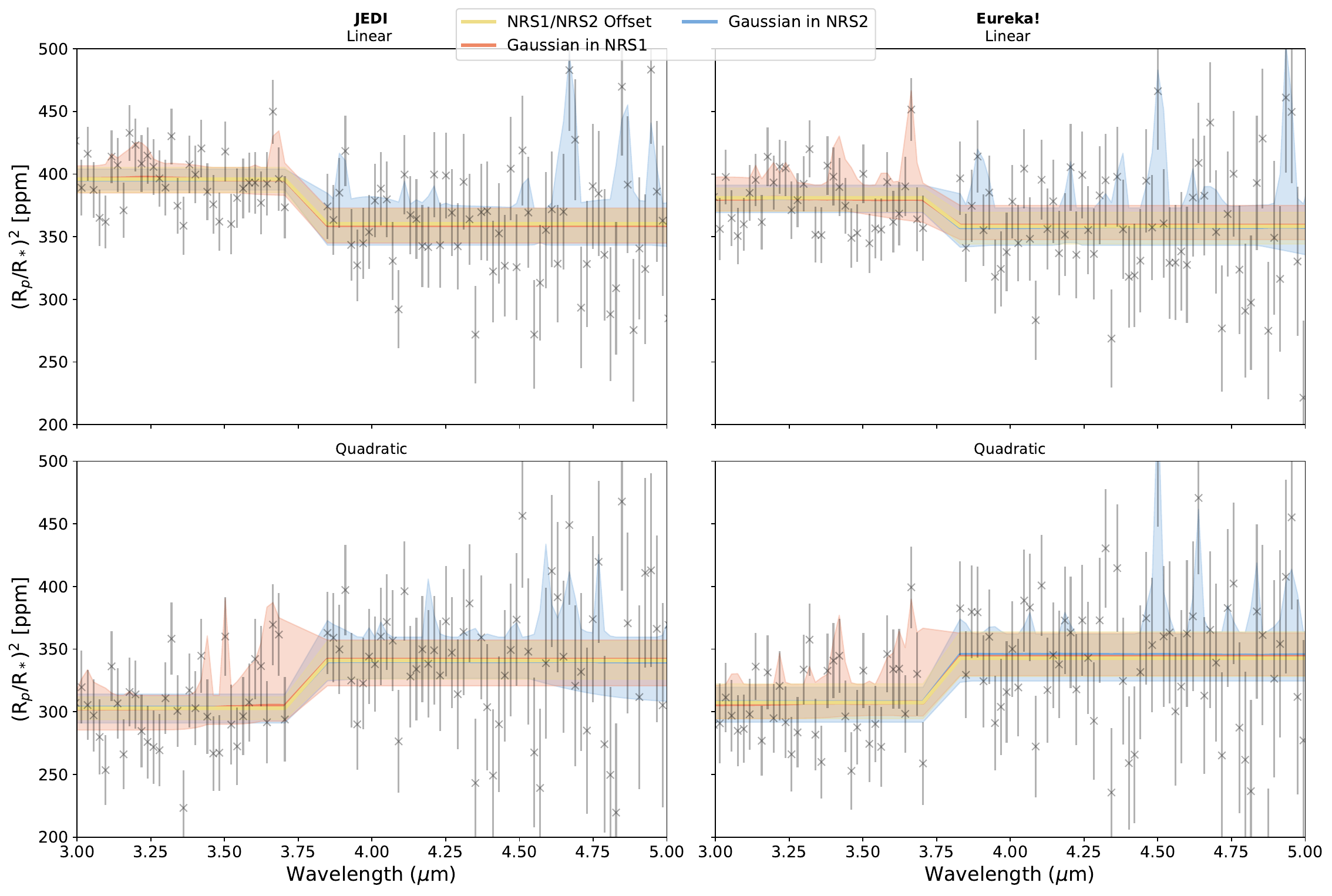}
    \caption{Results of the nonphysical model fits for both data reduction pipelines and types of fits (linear versus quadratic). Colored lines indicate the median fit for each of the tested models. The shaded colored bands show 3$\sigma$ intervals for each corresponding fit. Both data reduction and fitting type require an offset between NRS1 and NRS2 to fit the data but do not require any additional model complexity. }
    \label{fig:nonphys}
\end{figure*}

\begin{table*}[]
\centering
\caption{Results of Nonphysical Model Fits to both \jedi and \texttt{Eureka!} Data Reductions, Assessing both Systematics Model Choices -- Linear (L) and Quadratic (Q) -- Separately.}
\centering
\begin{tabular}{l|ccc}
                     & \multicolumn{3}{c}{\textbf{ExoTiC-JEDI (L/Q)}}           \\ \hline
 \textbf{Model Type} & $\ln$ Z                & $\chi^2/N$           & Parameter of Interest\\ \hline
 Zero Slope & -79.0/-69.0 & 1.43/1.24 & 383$\pm$3/ 316$\pm$4 \\
 Step Function & -64.0/-60.0 & 1.09/1.01 & -36$\pm$6/ 38$\pm$8 \\
 Slope & -66.0/-62.0 & 1.12/1.06 & -30$\pm$5/30$\pm$7 \\
 Gaussian NRS1 & -65.0/-60.0 & 1.09/1.0 & 3.3$\pm$0.2/3.6$\pm$0.2 \\
 Gaussian NRS2 & -65.0/-61.0 & 1.09/1.01 & 4.5$_{-0.5}^{+0.5}$/4.5$_{-0.5}^{+0.5}$ \\ \hline \hline

                     & \multicolumn{3}{c}{\textbf{Eureka! (L/Q)}}            \\ \hline 
                    
 \textbf{Model Type} & $\ln$ Z                & $\chi^2/N$           & Parameter of Interest\\ \hline
 Zero Slope & -71.0/-72.0 & 1.26/1.29 & 373$\pm$3/ 320$\pm$4\\
 Step Function & -67.0/-64.0 & 1.13/1.07 & -22$\pm$6/ 37$\pm$8\\
 Slope & -67.0/-67.0 & 1.13/1.12 &  -19$\pm$5/28$\pm$7\\
 Gaussian NRS1 & -68.0/-65.0 & 1.13/1.07 &  3.4$\pm$0.2/3.5$\pm$0.2\\
 Gaussian NRS2 & -68.0/-65.0 & 1.13/1.07 & 4.5$_{-0.5}^{+0.5}$/4.5$_{-0.5}^{+0.5}$ \\ \hline 
 \end{tabular}
 \label{tab:fits}

 \textbf{Note:}  The ``parameter of interest'' for each model is as follows: 1) for the zero-slope model, the $(R_p/R_*)^2$ baseline intercept in ppm units; 2) for the step function model, the offset between NRS1 and NRS2 in $(R_p/R_*)^2$ ppm units; 3) for the slope case, the gradient of the slope (ppm/$\mu$m); and 4) \& 5) for the Gaussian cases, the median of the proposed feature in $\mu$m.
 \end{table*}

    We follow the methodology of other COMPASS collaboration studies \citep[e.g.,][etc.]{Alderson_2025,Teske_2025_776c} to fit the spectrum with  nonphysical models. This allows us to quantify the presence of step functions, slopes, and/or any Gaussian-like features in either NRS1 or NRS2. We use the \texttt{Ultranest} \citep{ultranest} fitting code, which makes use of a nested sampling \citep{Buchner_nested_sampling} algorithm. Each of the runs is initialized with 700 live points (UltraNest documentation recommends at least 400). We test five models, shown in Table \ref{tab:fits}: (1) a zero-sloped flat line (1 free parameter), (2) a step function between NRS1 and NRS2 (2 free parameters), (3) a sloped line (2 free parameters), (4) one Gaussian feature permitted in the NRS1 wavelength range (5 free parameters), (5) one Gaussian feature permitted in the  NRS2 wavelength range (5 free parameters). For the latter two Gaussian models, the five free parameters consist of three parameters describing the Gaussian (feature wavelength center, feature amplitude, and feature width) with two additional parameters describing the baseline of NRS1 and NRS2. The prior range for the feature wavelength center is set to the NRS1 wavelength range for case \#4 and NRS2 wavelength range for case \#5. For each model setup, data reduction pipeline, and systematics model used,  
we compute a Bayesian evidence ($\ln$ $Z$) and a chi-squared normalized by the number of data points ($\chi^2$/$N$), and also report the 1$\sigma$ constraint interval of the parameter of interest. The results are shown numerically in Table \ref{tab:fits} and visually in Figure \ref{fig:nonphys}. 

For all \texttt{ExoTiC-JEDI} and \texttt{Eureka!} reductions, detector offsets are needed to fit the data ($\Delta \ln Z \gtrsim 5$; generally classified as strong evidence by \citealt{Trotta_2008_bayes}). For both pipelines, a negative offset (20-30~ppm) is needed when a linear fit is used, and a positive offset ($\sim35$ ppm) is needed when a Quadratic fit is used. These offsets are consistent with the difference in transit depth between NRS1 ($\sim$  -33 ppm) and NRS2 ($\sim39$ ppm) for the white light curves. This suggests that the type of fit (quadratic versus linear) affects the resultant data reduction more than the choice of pipeline. No other model is preferred when compared to the NRS1/NRS2 step function model, suggesting the spectrum is featureless and flat (i.e., no slopes are present that may be indicative of scattering or other opacities). 

\section{Constraints on Atmospheric Properties} \label{sec:modeling}


\begin{figure}[b!]
\centering

\subfloat{%
  \includegraphics[width=0.48\textwidth]{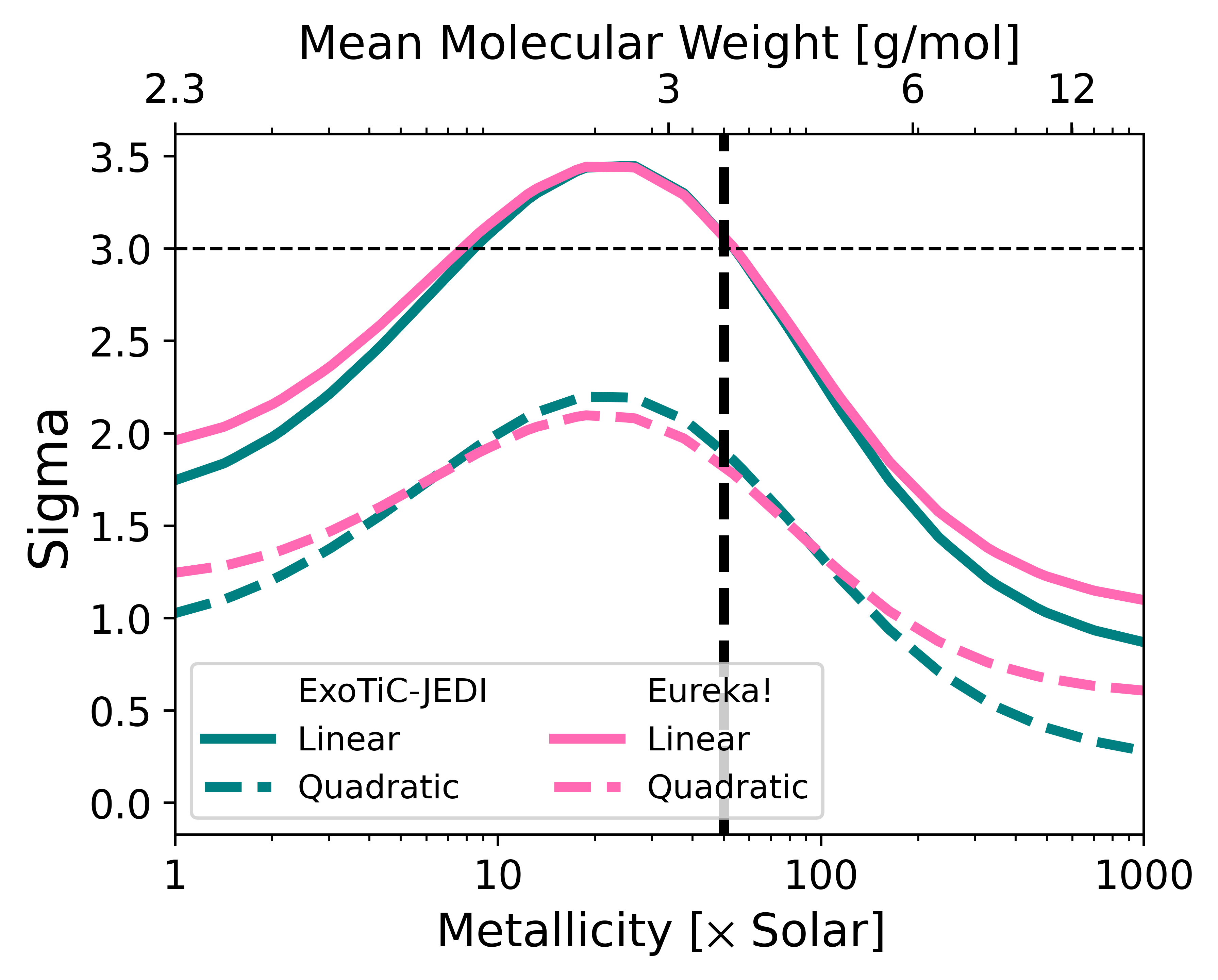}%
  \put(-255, 195){\scriptsize \textbf{(a)}}%
  \label{fig:linspec}
}\hfill
\subfloat{%
  \includegraphics[width=0.48\textwidth]{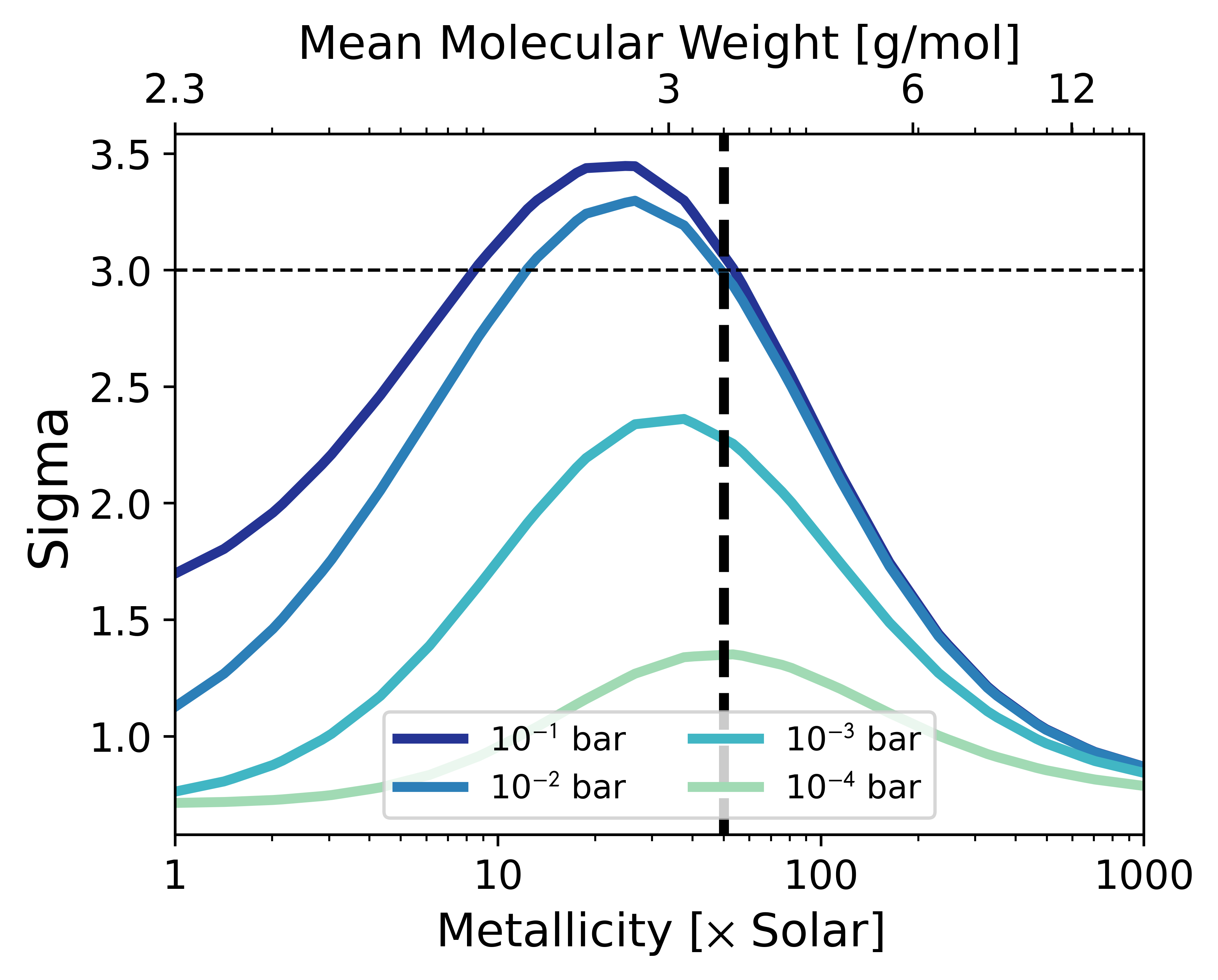}}%
  \put(-255, 195){\scriptsize \textbf{(b)}}%
  \label{fig:quadspec}
    \caption{Results showing what atmospheric metallicities for HD 15337~b can be reasonably ruled out at what sigma-confidence levels, using a solar C/O ratio. Models above the 3$\sigma$ horizontal dashed reference line can be ruled out by the data. The top panel shows the difference between data pipelines and systematic models with a cloud top pressure fixed at 10$^{-2}$~bar. 
    When a quadratic systematic model is used to fit the data, the atmosphere is unconstrained at the $3\sigma$ level. The bottom panel shows the effect of different opaque pressure levels for the ExoTiC-JEDI linear systematic model. As discussed in \S \ref{subsec:esc_mod}, the vertical black dashed line that appears in both figures is the minimum atmospheric metallicity  permitted by atmospheric escape models (i.e., metallicities to the right of the line are allowed).}
    \label{fig:limits}
\end{figure}

To complement the nonphysical model study, we also determine what limits can be placed on the atmosphere of HD 15337 b by using a set of physically motivated models. This also follows the methodology of previous COMPASS analyses \citep[e.g.,][etc.]{Alderson_2025,Teske_2025_776c}. For completeness here, we briefly describe the model setup. We use the open-source spectral model \texttt{PICASO-v3} \citep{Batalha_2019} coupled with chemical equilibrium calculations from \texttt{photochem} \citep{Wogan2023}. Specifically, we create a grid of transmission spectra as a function of two parameters: atmospheric metallicity and opaque pressure level. For each model spectrum, we prescribe a simple pressure-temperature parameterization using the methodology of \citet{Guillot2010A&A...520A..27G} (function \texttt{guillot\_pt} in \texttt{PICASO}). To compute the equilibrium chemistry, we run two carbon-to-oxygen ratios over a grid of 20 log-even spaced metallicities between the range $\log$M/H=[0,3] relative to solar. Note that recent work has suggested that sub-Neptunes as a population may have subsolar carbon-to-oxygen ratios as a result of carbon partitioning into the metal phase in the deep interior \citep{Werlen2025ApJ...988L..55W}. Therefore, we choose C/O ratios of solar \citep[=0.458;][]{2009LanB...4B..712L} and C/O=0.5$\times$Solar for exploration. We find that the results change by a negligible amount from C/O=0.5$\times$solar to solar, and so continue our modeling with a solar C/O ratio. We account for clouds by including a thick (optical depth $\tau=10$) gray source of opacity at a specified pressure level such that no other sources of opacity at higher pressures (i.e. lower altitudes) are seen. Our grid includes five opaque pressure levels spanning 1-10$^{-4}$~bar. 
\begin{figure*}
    \centering
    \includegraphics[width=1\linewidth]{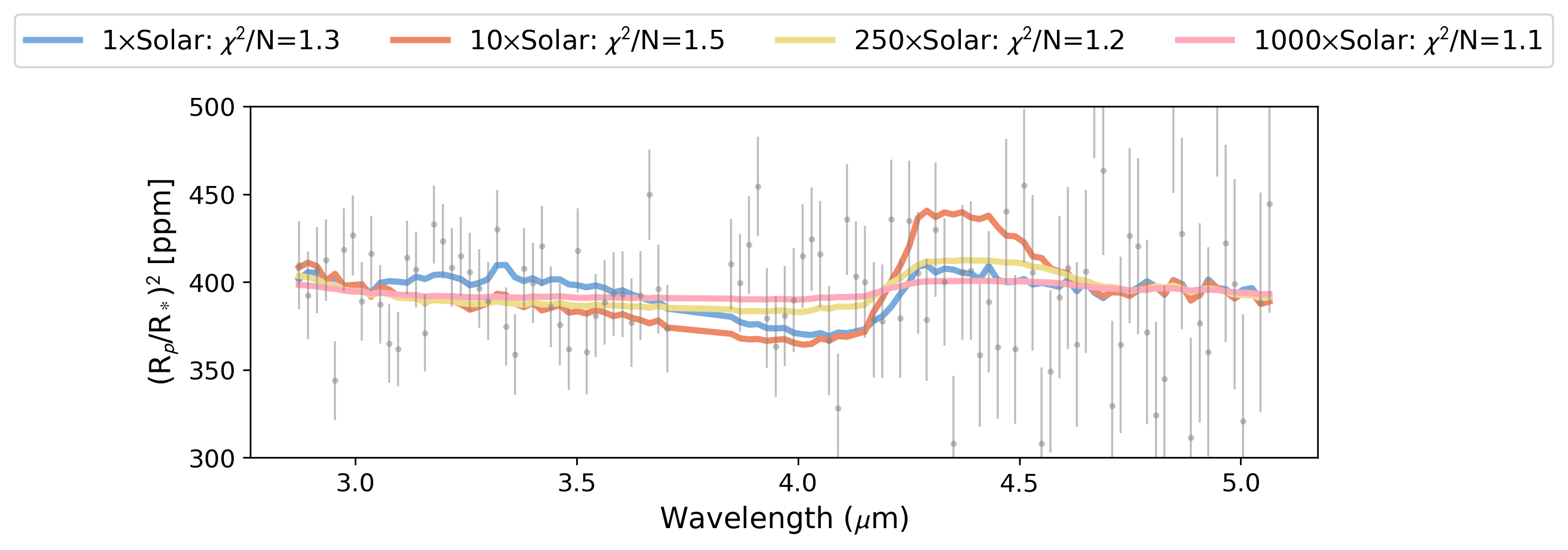}
    \caption{Representative spectra at different metallicities are shown with the spectrum produced by the \jedi data reduction and the linear systematics model. All spectra shown are computed at solar C/O with no observable cloud deck. The data have been adjusted to account for the offset using the results shown in Table \ref{tab:fits}. The reduced $\chi^2$/$N$ are shown for reference. }
    \label{fig:spec}
\end{figure*}

For each spectrum generated, we first adjust the data with the median offset computed from our nonphysical step function (offset between NRS1 andNRS2) fit (Table \ref{tab:fits}). Note, we also allow offsets to vary freely but find no difference in our resultant interpretation. Then for each model in our grid, we compute the  $\chi^2$ normalized by the number of data points,  which can then be converted to a $p$-value and associated $\sigma$-confidence. \citet{Teske_2025_776c}  explored how this simple framework compared to full Bayesian-based retrievals and determined that this framework 
rules out higher-metallicity scenarios, but only in the case where some structure appeared in the data. For example, for one of the data reductions published by \citet{Teske_2025_776c}, which showed no preference for a Gaussian feature, both methods produced a similar lower limit on the allowed atmospheric metallicity of 220$\times$Solar. However, in another data reduction, where there did appear to be some structure in NRS1, the different methods produced limits of 180$\times$Solar and 240$\times$Solar for the retrieval and forward modeling cases, respectively. Since our nonphysical modeling analysis shows no preference toward Gaussian or slope-like structure, this forward modeling approach is expected to have the same outcome as a retrieval. 

The results of the physical modeling are shown in Figure \ref{fig:limits} for both data reduction pipelines and systematic models, using a solar C/O ratio. The bottom panel shows our sensitivity to opaque pressure level. For the linear fits (solid lines, top panel), both pipelines exceed the horizontal dashed 3$\sigma$ reference line in the range $10\times$ solar $<$~M/H~$<55\ \times$~solar. As has been documented \citep[e.g.,][]{2018AJ....156..252M}, the lowest M/H values are also difficult to rule out because the abundances are not high enough to increase the cross-sectional strength of the gas above the continuum absorption level. 
As shown in the bottom panel of Figure \ref{fig:limits}, for a higher-in-altitude opaque pressure-level case of $10^{-2}$~bar, the limits shift to $12\ \times$~solar $<$~M/H~$<50\ \times$~solar. At $10^{-3}$~bar, no inferences above 3$\sigma$ can be made. Similar to the nonphysical models, the biggest difference in atmospheric limits arises from the use of the quadratic (dashed line) versus linear fits. For the quadratic fits, no atmospheric limits can be placed for HD 15337~b because they produce larger spectral error bars than the linear fits, across both data reductions (see Table \ref{tab:errs}). 

Overall, these atmospheric limits are less constraining 
than the limits placed by previous COMPASS studies. This is  due to the relatively high density of this planet ($6.458^{+0.518}_{-0.510} \space g/cm^3$ when compared to the other COMPASS targets \compass. This leads to a decrease in the scale height of the atmospheres, which causes generally smaller absorption features \citep[e.g.,][]{Ehrenreich}, and therefore a flatter spectrum. Additionally,  HD 15337 b (T$_\mathrm{eq}\ =$ 1006~K) is the hottest target in the COMPASS sample. 
 At the expected temperature of HD 15337 b, CH$_4$ does not contribute substantial opacity, especially toward higher metallicities. For reference, Figure \ref{fig:spec} shows the \jedi linear fit spectrum with model spectra at a few representative metallicities. Therefore, our ability to rule out metallicity scenarios is relies solely on the presence of CO$_2$ features in the wavelength range of NRS2.

\section{Discussion} \label{sec:discussion}
In this section, we will use our results to comment on possible formation pathways as well as the likelihood of the presence of an H$_2$/He envelope using atmospheric escape models, and we will place our spectrum in the context of previous sub-Neptune and super-Earth atmospheric observations such as those of HD 15337 c. In the following subsections, we will hypothesize as to why our spectrum is featureless and present possible paths forward.


\subsection{Interior modeling} \label{subsec:interior}

Given that the spectrum of HD 15337 b is featureless, one possibility is that the planet does not have an atmosphere or envelope at all. To test this possibility, we perform a retrieval of possible planet bulk compositions using interior structure models to determine whether the density of HD 15337 b is compatible with that of a bare rock. The mass and radius of HD 15337 b previously reported by \cite{Dumusque2019a} and \cite{Gandolfi2019} are compatible with an Earth-like composition at the 1$\sigma$ level. On the other hand, the revised parameters calculated by \cite{Rosário2024} 
result in a lower bulk density that is $\sim3 \sigma$ away from the Earth-like composition at the mass of HD 15337 b. 

\begin{figure}
\centering

\subfloat{%
  \includegraphics[width=0.5\textwidth]{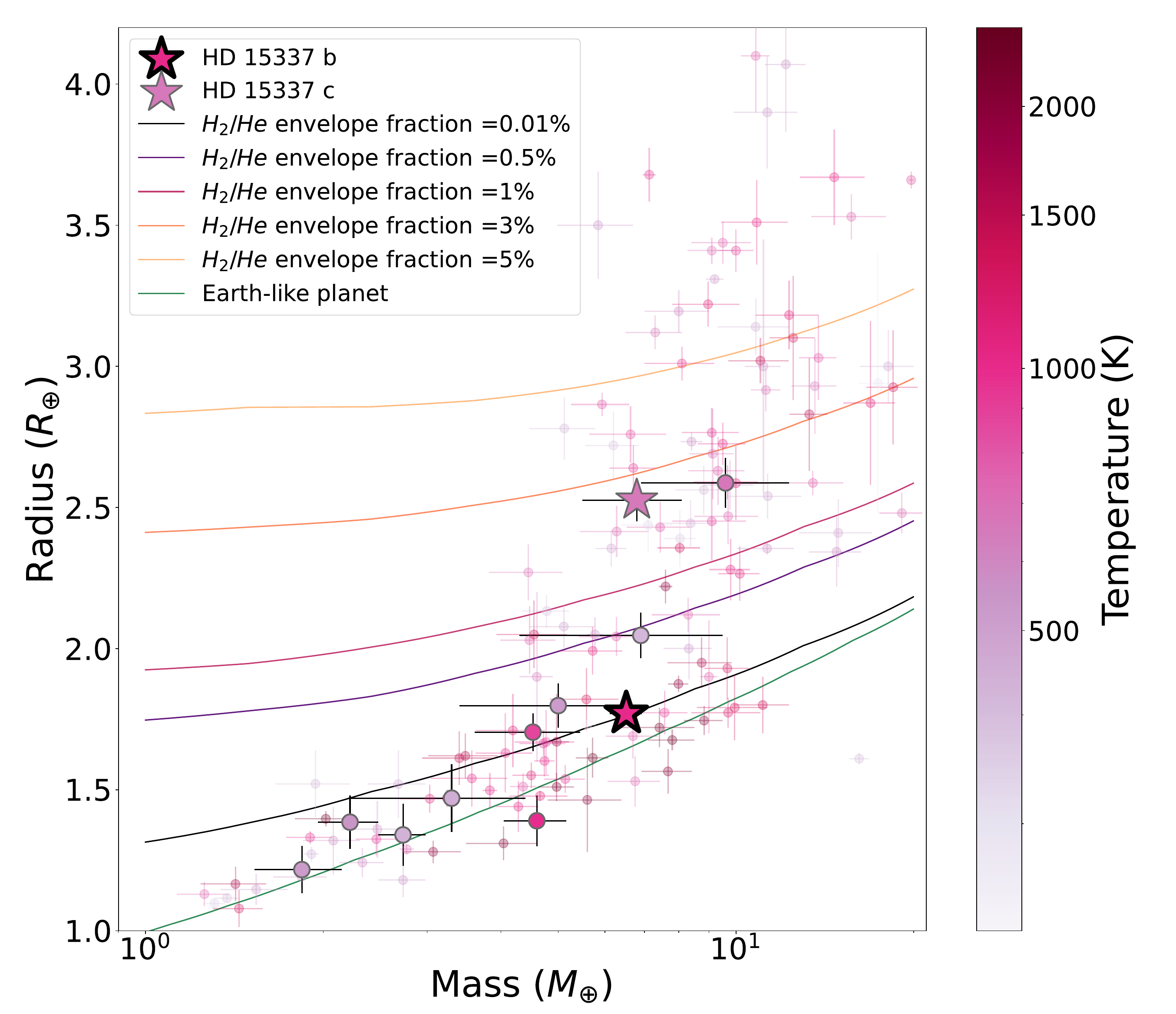}%
  \put(-270, 200){\scriptsize \textbf{(a)}}%
  \label{fig:hhe}
}\hfill
\subfloat{%
  \includegraphics[width=0.5\textwidth]{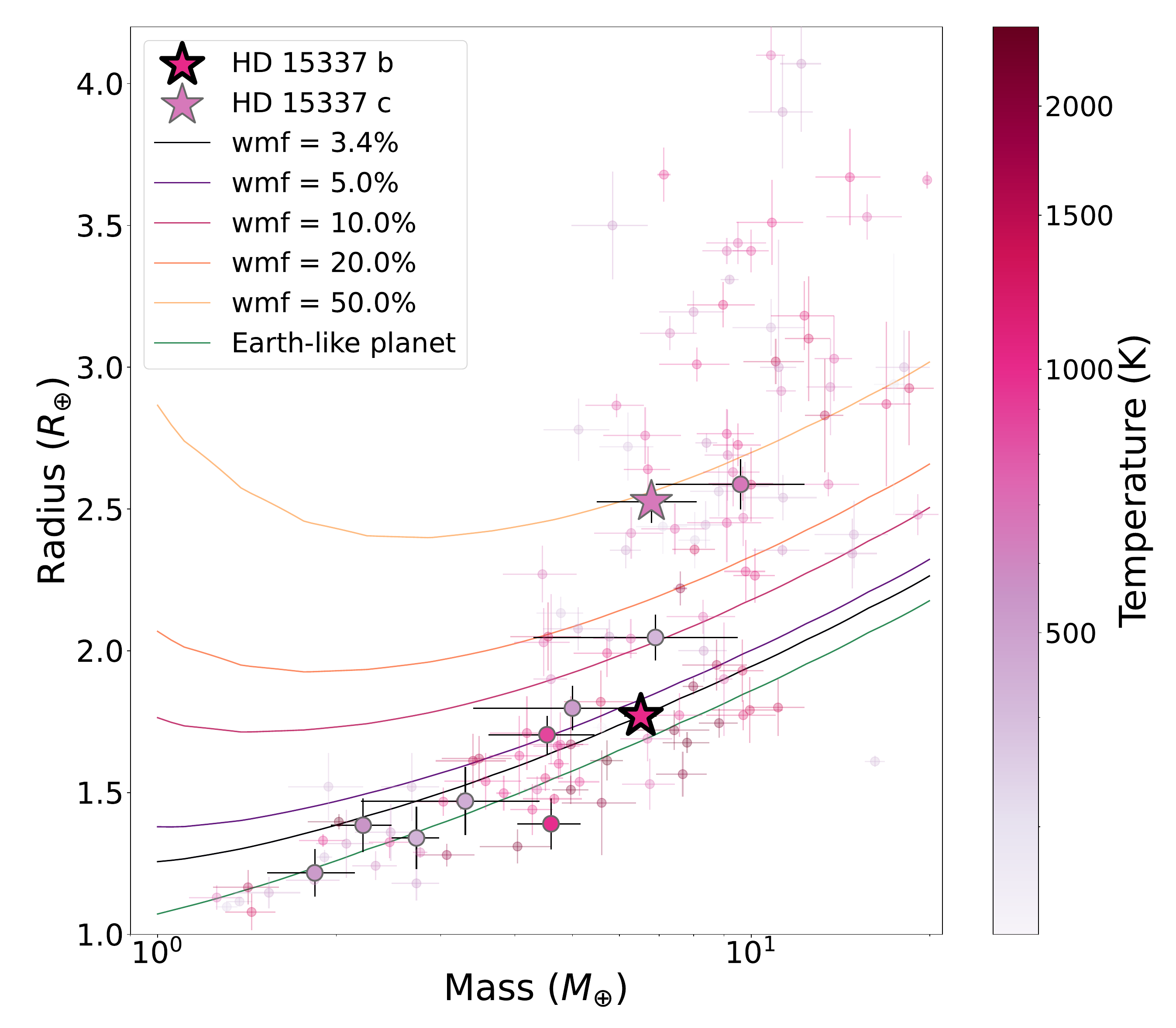}%
  \put(-270, 200){\scriptsize \textbf{(b)}}%
  \label{fig:water}
}

\caption{Mass-radius diagram of 
exoplanets from the NASA Exoplanet Archive as of 2025 June 13. Our planet selection for this plot follows the selection criteria listed by \citet{murphy2023tesskecksurveyxvimass}, namely that they have $>50\%$ fractional precision on mass and $15\%$ fractional precision on radius. We also only include planets that have measured masses, radii, and errors for both values. The top plot has composition curves for H$_2$-He dominant atmospheres from \citet{Lopez2014}, and the bottom plot has composition curves for irradiated ocean planets from \citet{Aguichine2021}. We have marked the COMPASS planets by keeping them fully opaque while setting the other targets to be semitransparent. We further highlight HD 15337 b and c by plotting them as stars, with HD 15337 b also having a black border around the star. The error on mass and radius for HD 15337 b are relatively small, and are fully behind the marker. Additionally, the upper bound for radius of HD 15337 c is also behind the marker.}
\label{fig:MR}

\end{figure}

This new density can be explained by an interior without an iron core (100\% silicate mantle interior) or by an Earth-like body with a thin volatile envelope, as shown in Figure \ref{fig:MR}.
In the latter case, we use the planetary properties from \citet{Rosário2024} to infer the planet’s bulk composition in a Bayesian framework
using the interior model grids of \citet{Lopez2014} (hereafter LF14) and \citet{Aguichine2021} (hereafter A21) as previously done in \cite{alderson2024jwstcompassnirspecg395htransmission}, \cite{Wallack2024}, and \cite{Scarsdale_2024_175}. The  LF14 grid corresponds to H$_2$/He-rich planets, where the model assumes a $1~\times$ solar metallicity atmosphere on top of a a pure H$_2$/He envelope and an Earth-like core, while the A21 grid corresponds to steam worlds, which are planets with pure steam atmospheres on top of a pure supercritical H$_2$O envelope and an Earth-like core.

The LF14 model assumes an Earth-like interior 
below a hydrogen-dominated envelope, and we fix the iron core mass fraction $x_{\mathrm{core}}^\prime=0.325$ in the A21 model to reproduce this behavior. In both models, we adopt Gaussian priors on the planet's mass and equilibrium temperature. The LF14 model also requires the system's age, for which we chose a uniform prior from 5.7 to 13.4 Gyr due to the large uncertainties in age reported in Table \ref{tab:properties}
, which may lead to unphysical values at 2$\sigma$ and 3$\sigma$. The constraint on the radius is introduced as a Gaussian term in the likelihood $\mathcal{L}$, following the Bayesian framework described by Eqs. (1) and (2) of \cite{Dorn2017}. For the A21 model, we set a uniform prior on the bulk water mass fraction (WMF) from 0 to 100\%. For the LF14 model, since small values are expected for the envelope mass fraction $f_{\mathrm{env}}$, we sample the model in $y = \log f$ and add the Jacobian $\ln \left| \frac{\mathrm{d}f}{\mathrm{d}y}\right| = y$ to the log-likelihood $\ln \mathcal{L}$, so that the prior on $f_{\mathrm{env}}$ is also flat. Both models are extrapolated to the airless bare-rock radius with the Earth-like model from \cite{Zeng2016}, as done by \cite{Piaulet2021} and \cite{Piaulet_Ghorayeb_2024_gj9827}. The sampling is done with \texttt{emcee} \citep{Foreman-Mackey2013}, which produces posteriors on WMF and $f_{\mathrm{env}}$ given our constraints and the models. 

We find that the bulk volatile content of HD 15337 b is $3.4\%\pm 1.1\%$ H$_2$O, or $0.013^{+0.034}_{-0.012}\%$ H$_2$/He with $1~\times$ solar metallicity (in log space, $\log (f_{\mathrm{env}}) = -1.91^{+0.57}_{-1.14}$), where the percentages are given in terms of the planet's bulk mass. Such a small inferred H$_2$/He mass fraction is consistent with a radiative atmosphere of non-negligible thickness ($\sim10^2-10^3$ bar of surface pressure) atop the core \citep{Tang25}, rather than a convective envelope. In this section, the $1~\times$ solar metallicity and pure H$_2$O envelopes represent end-member compositions, chosen due to the lack of interior model grids that allow us to explore all possible envelope metallicities. The two values of envelope mass fraction must be interpreted as the range of possible bulk volatile compositions that accounts for present-day properties, but without including constraints from the spectra from JWST and more detailed modeling of the system's history. Since the transit spectroscopy data rule out a $1~\times$ solar metallicity atmosphere, we expect that a higher-metallicity envelope would represent an envelope mass fraction $f_{\mathrm{env}}$ greater than $0.013^{+0.034}_{-0.012}\%$, but lower than $3.4\%\pm 1.1\%$.

Given the precision on the bulk properties of HD 15337 b, the analysis in this section suggests the presence of either a volatile, high-metallicity envelope or a radiative atmosphere when an Earth-like core is assumed. This analysis reflects the range of HD 15337 b's possible present-day bulk composition, but is limited to its properties as currently measured and does not account for its history.
To address this limitation, in the next section we narrow down the range of present-day bulk compositions using arguments from atmospheric escape.



\subsection{Atmospheric escape modeling}\label{subsec:esc_mod}
To further constrain the range of possible bulk compositions of HD 15337 b, we construct planetary interior and evolution models that incorporate both thermal contraction and atmospheric escape. We adopt the framework of \citet{Tang_2025b}, which combines the thermal evolution model of \citet{Tang25} with photoevaporation calculated via a 1D hydrodynamic simulation \citep{Murray-Clay09} at each time step. The model also accounts for boil-off, a short-lived mass-loss process triggered by disk dispersal \citep{Owen16}, which typically dominates the total mass loss and significantly impacts radius evolution.

The planet is evolved from the post-formation epoch to its present age using the observed parameters listed in Table \ref{tab:properties}. For each model, we vary the core mass to match the observed planetary mass at the end of the simulation. We evaluate a range of atmospheric metallicities (1-300$\times$ solar) assuming a solar H$_2$/He ratio. The atmospheric metallicity is assumed to remain constant throughout the evolution (i.e., no volatile exchange is considered). Since atmospheres with greater metallicity are less prone to atmospheric escape, this modeling approach allows us to determine the minimum metallicity of the atmosphere required to keep a thin primordial volatile envelope and reproduce the planet's present-day properties. 

\begin{figure*}[h!]
    \centering
    \includegraphics[width=\linewidth]{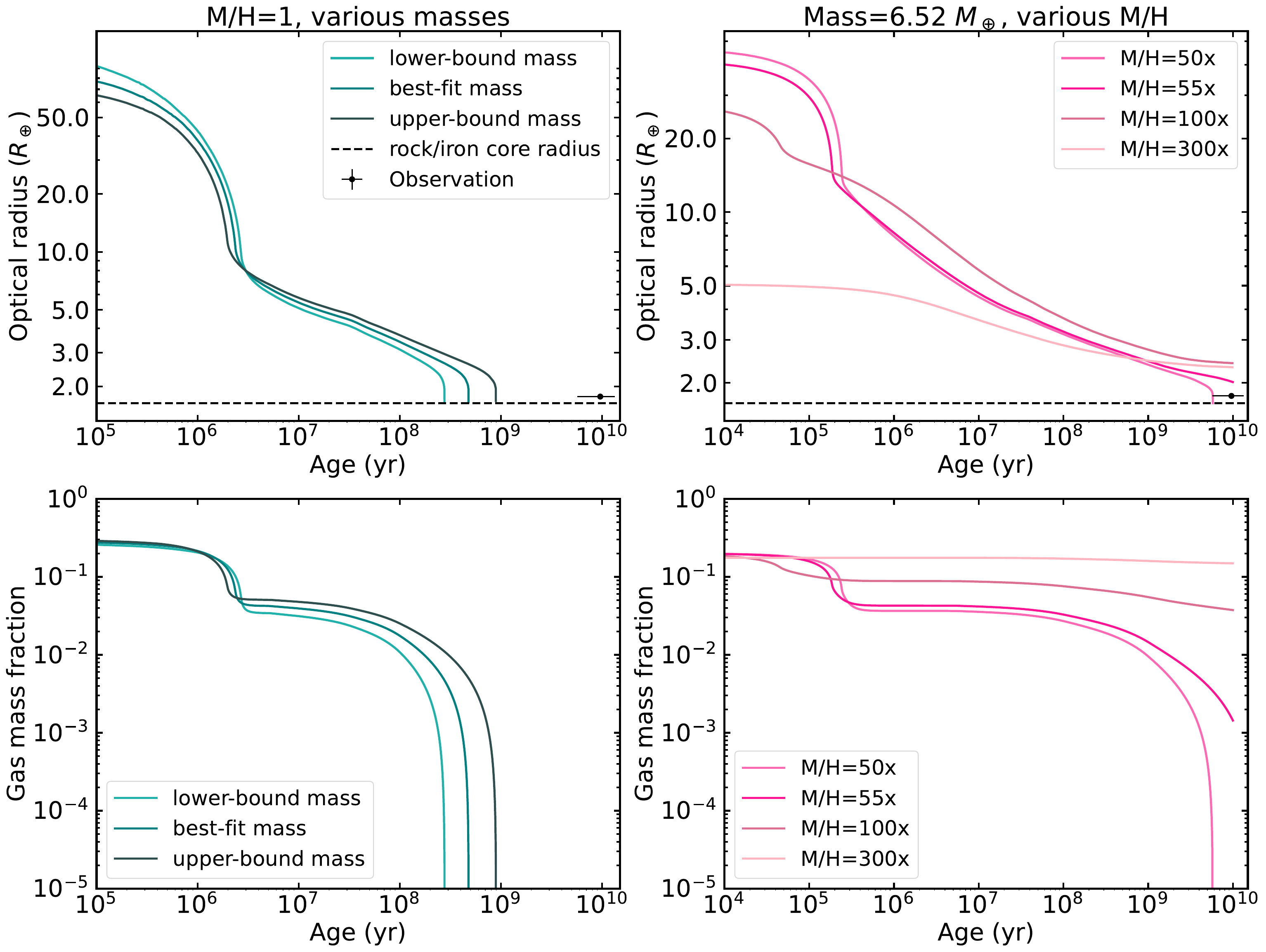}
    \caption{Atmospheric escape modeling results. The top panels show how the envelope radius changes with time and the bottom panels show how the hydrogen/helium mass fraction changes with time as the envelope escapes. The left panels show models assuming solar metallicity, with the final planetary mass varied within the observational uncertainty. The evolution of a planet whose final mass equals the best-fit value from \citet{Rosário2024} is shown in teal (the center line), the lower-bound of the mass in a lighter teal (the leftmost line at the bottom of the plot) and the upper-bound mass in gray (the rightmost line at the bottom of the plot). The right panels vary the atmospheric metallicity while fixing the final planetary mass to the best-fit observed value. Four atmospheric metallicities are considered -- 50$\times$, 55$\times$, 100$\times$, and 300$\times$ solar -- with the result that a 50 $\times$ solar atmosphere would be lost by 5.7 Gyr (the lower 1-$\sigma$ bound on the stellar age), while $\geq 55~\times$ solar atmospheres could persist. As such, our modeling suggests that HD 15337 b cannot retain a primordial atmosphere that has a metallicity $\leq 50~\times$ solar.}
    \label{fig:escape}
\end{figure*}

The largest source of uncertainty in the radius evolution arises from the planetary mass: lower-mass planets possess larger atmospheric scale heights, which strongly enhance both the boil-off and photoevaporation mass-loss rates. We therefore adjust the core mass so that at the end of the simulation, the mass of the planet falls within the 1-sigma observational error bars. Across the allowed range, our models indicate that HD 15337 b loses its primordial H$_2$/He envelope on a timescale much shorter than the system age of 9.6 Gyr (or the 1$\sigma$ lower limit of 5.7 Gyr) if a solar-metallicity envelope is assumed. Specifically, the envelope lifetime is 0.28 Gyr at the lower-bound mass and 0.89 Gyr at the upper bound, as seen in the left panels of Figure \ref{fig:escape}. 

In the right panels of Figure \ref{fig:escape}, we vary atmospheric metallicity and show that HD 15337 b would evolve into a terrestrial planet devoid of primordial H$_2$/He if the atmospheric metallicity is $\leq$50$\times$ solar. When we assume an Earth-like core mass fraction, the predicted rock/iron core radius (dashed black line in Figure \ref{fig:escape}) 
is approximately 6\% smaller than the observed radius. If HD 15337 b does not retain its primordial envelope, this discrepancy can be explained either by a non-Earth-like core composition (e.g., a silicate-rich interior) or by the presence of a secondary atmosphere produced through volatile outgassing \citep{Kite2020-PNAS}. 

Conversely, in order to retain a primordial envelope, the initial atmospheric metallicity of HD 15337 b would need to be high ($>$50$\times$ solar). Our models initialize the evolution assuming an envelope mass fraction motivated by the formation model of \citet{Ginzburg16} (G16 hereafter). At high metallicities (e.g., 100-300$\times$ solar), envelopes are less susceptible to atmospheric escape, and can thus remain relatively massive (bottom right panel in Figure \ref{fig:escape}) and physically extended (top right panel in Figure \ref{fig:escape}) under the G16 prescription. Reconciling a high-metallicity primordial envelope with the observed radius therefore requires an initially much smaller envelope mass fraction than the G16 prescription. 

\begin{figure}[h!]
    \centering
    \includegraphics[width=\linewidth]{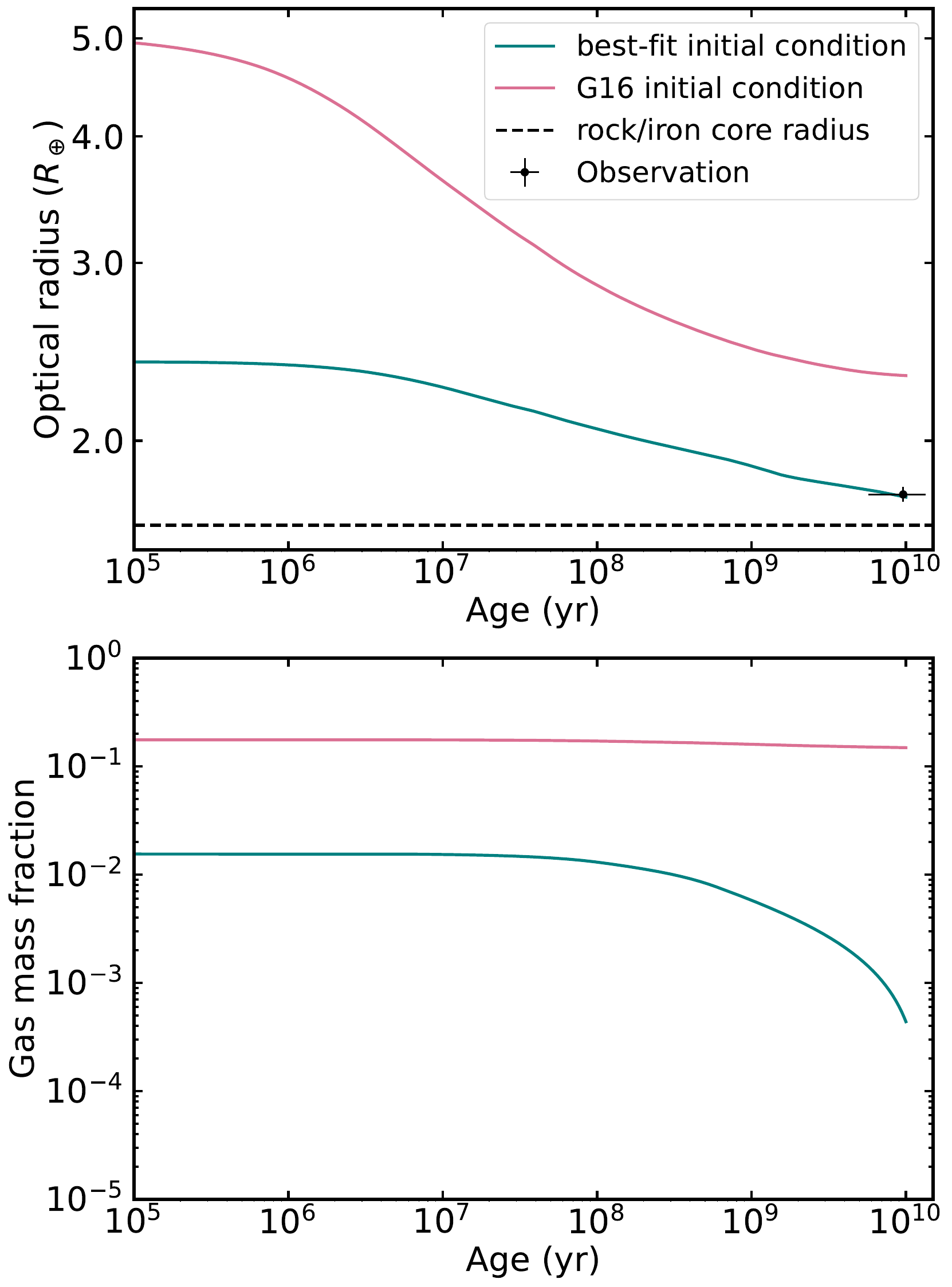}
    \caption{Evolutionary tracks for model planets with different initial conditions. Adopting the fiducial G16 initial envelope mass fraction from planet formation models, the planet is largely resistant to atmospheric escape and retains a large radius after 5 Gyr of evolution (pink). In contrast, reproducing the observed radius requires significantly smaller initial and present-day envelope mass fractions (cyan).}
    \label{fig:escape.best-fit}
\end{figure}

In Figure \ref{fig:escape.best-fit}, we compare the evolution tracks initialized using either the fiducial G16 scaling (pink; same model as in the right panels of Fig. \ref{fig:escape}) or a smaller initial envelope mass that reproduces the present-day radius (cyan), for the 300 $\times$ solar case. For the best-fit model, we predict a present-day envelope mass fraction of 0.03\%, with an initial mass fraction of 1.5\%.  As the G16 prescription is derived for accretion of low-metallicity gas envelopes, it could overestimate the initial volatile mass in the high-metallicity regime, where the initial mass of metal-rich envelopes is expected to be limited by the availability of icy solids during formation \citep{Venturini16, Chakrabarty}. As such, an initial envelope mass fraction of 1.5\%, although small, is physically plausible.


In summary, we identify three viable scenarios, all ruling out atmospheres with low present-day mean molecular weight: (1) a 
planet with a high-metallicity primordial envelope ($>$50$\times$ solar, see right panels of Fig. \ref{fig:escape} as well as \ref{fig:escape.best-fit}) with a low initial mass fraction; (2) a terrestrial planet hosting a high-metallicity secondary atmosphere (e.g. a steam world (see Section \ref{subsec:interior}); or (3) an airless bare rock with a small iron core (see Section \ref{subsec:interior}). 
A primordial envelope where volatiles were accreted from solids is expected to have a supersolar C/O ratio, whereas a secondary atmosphere with endogenous H$_2$O is expected to have a subsolar C/O ratio \citep{Kite2021}. If we are able to measure the C/O ratio of HD 15337 b in the future, potentially through additional transit observations, we could shed light on the physical processes that shape the composition of super-Earths.

\subsection{Comparison with other planets}\label{sec:comp}
There are two planets that share similarities to HD 15337 b and warrant a comparison of their resulting atmospheric constraints.
The first is HD 15337 c, the other confirmed planet in this system, which was also observed in transit by the COMPASS program using NIRSpec/G395H, as described by \citet{wallack_402c}. The second planet is TOI-421 b, a hot sub-Neptune whose atmosphere was observed using both NIRSpec/G395H and NIRISS/SOSS by \citet{davenport2025toi421bhotsubneptune}. These three planets all have very similar masses ($6.5^{+0.4}_{-0.4}\space M_{\oplus}$ for HD 15337 b, $6.8^{+1.3}_{-1.1}\space M_{\oplus}$ for HD 15337 c, and $6.7\pm0.6\space M_{\oplus}$ for TOI-421 b). HD 15337 c and TOI-421 b lie above the gap in mass-radius space at similar radii ($2.53^{+0.09}_{-0.08}\space R_{\oplus}$ for HD 15337 c and $R = 2.64\pm0.08\space R_{\oplus}$ for TOI-421 b) but have different temperatures ($T_{eq} = 646.1^{+8.4}_{-9.0}\space K$ for HD 15337 c and $T_{eq} = 922\pm14$ $ K$ for TOI-421 b). HD 15337 b, on the other hand, lies below the mass-radius gap at a radius of $1.77R_{\oplus}$, but has a similar temperature ($T_{eq} = 1006^{+13}_{-14}\space K$) to TOI-421 b ($T_{eq} = 922\pm14$ $ K$). The equilibrium temperatures of HD 15337 b and TOI-421 b lie in the regime where CH$_4$ is expected to contribute less to the spectrum \citep{2013ApJ...777...34M}, and hazes may or may not be present \citep{Estrela_2022}.
 
Ultimately though, the limits, constraints, and nondetections of these three systems differ despite seemingly similar properties. It is important to note that HD 15337 b ($6.458^{+0.518}_{-0.510}\space g\ cm^{-3}$) has a significantly different density than HD 15337 c ($2.303^{+0.505}_{-0.414}\space g\ cm^{-3}$) \citep{Rosário2024} and TOI-421 b ($2.0\pm0.3\space g/cm^3$) \citep{davenport2025toi421bhotsubneptune}, 
leading to different scale heights for equivalent metallicities. 
These correspond to scale heights of $152\space km$, 193 km, and 292 km assuming $1\ \times$ solar atmospheric metallicity for HD 15337 b, HD 15337 c, and TOI-421 b, respectively. Based on predictions of scale height alone, TOI-421 b has the easiest atmosphere of the three to observe and HD 15337 b is the most challenging. Generally, this maps to the published atmospheric inferences made on these three targets, with some additional differences in observing strategy and planet temperature, as outlined below. 

 \citet{davenport2025toi421bhotsubneptune} find that the atmosphere of TOI-421 b is consistent with a $1\space \times$ solar metallicity atmosphere, which was inferred  through the detection of water shortward of 3$\mu$m in the NIRISS/SOSS wavelength range. However, \citet{davenport2025toi421bhotsubneptune} did not detect any statistically significant molecular features in the NIRSpec/G395M wavelength range. 
 Therefore, our data alone could not rule out the exact atmospheric scenario inferred for TOI-421 b given our wavelength range and the species they detect. 

 When comparing our results with the analysis of HD 15337 c \citep{wallack_402c}, our results rule out a more narrow parameter space of atmospheric metallicities. 
The precision on the data between the two planets is consistent, with our median precision at $\sim23$ ppm/$\sim41$ ppm for the NRS1/NRS2 linear fit and $\sim30$ ppm/$\sim53$ ppm for the 
NRS1/NRS2 quadratic fit for both \jedi and \texttt{Eureka!} while \citet{wallack_402c} have a median precision of $\sim40$ ppm and $\sim70$ ppm for visit 1 and $\sim30$ ppm and $\sim54$ ppm for visit 2 for NRS1 and NRS2, respectively. However, a few other differences make 
HD 15337 b a more challenging system. First, as pointed out, the scale height for HD 15337 b is lower than for HD 15337 c (152 km and 193 km at 1 $\times$ solar for b and c, respectively). However, this difference in scale height only translates to a $\sim$10~ppm
difference in expected CO$_2$ feature height. The other main contributing difference between these targets is the equilibrium temperature of the two planets. The lower temperature of HD 15337 c 
leads to CH$_4$ features in the predicted spectrum, which gives planet c an additional $\sim25$ ppm spectral deviation from a flat line at 3.3$\mu$m.
Combined, \citet{wallack_402c} are able to rule out a wider parameter space in atmospheric metallicity --- $\le310\ \times$ solar for their 
\texttt{Tiberius} reduction and $\le600\ \times$ solar for their \texttt{Eureka!} reduction versus $<50\ \times$ solar  for HD 15337 b.

\section{Summary and Conclusion} \label{sec:conclusion}
We have presented the JWST NIRSpec/G395H transmission spectrum of HD 15337 b with two independent data reductions performed with \jedi and \texttt{Eureka!} (as described in Sections \ref{sec:jedi} and \ref{sec:eureka}) for two different systematic models 
--- linear and quadratic. Each of these reductions produces spectra consistent with a flat line with an offset between detectors (negative for the linear fit and positive for the quadratic fit), down to our achieved minimum precision of 21.1 ppm/27.2 ppm (for the linear and quadratic systematic fits, respectively) for \texttt{ExoTiC-JEDI}, and 20.9 ppm/26.6 ppm for the same models using \texttt{Eureka!}. We are able to use the spectra from the linear model to place constraints on the atmospheric metallicity and mean molecular weight of the atmosphere. We find no evidence of  transmission features, as described in Sections \ref{sec:feature} and \ref{sec:modeling}.



We test whether our data are better fit using a simple linear or a quadratic systematics model. There are trade-offs for both models, as the quadratic fit produces white light-curve residuals with less overall structure than the linear fit, implying that the quadratic is a better systematics model to use. However, it also influences our fit values of $R_p/R_*$, which results in larger error bars on the transmission spectrum (as seen in Figure \ref{fig:specs}) and therefore diminishes our ability to place metallicity constraints on the atmosphere (see Figure \ref{fig:limits}). 
However, with the linear model, we are able to rule out metallicities from $10-55\ \times$ solar for a cloud-free, solar C/O atmosphere with both \jedi and \texttt{Eureka!} and $10-50\ \times$ solar for a subsolar C/O atmosphere. We also rule out metallicities from $12-50\ \times$ solar for a $10^{-2}$ bar opaque pressure level. 

Finally, we are able to place additional constraints on the bulk composition of the planet and its atmosphere through interior and atmospheric escape models. With the combination of these models, we find that there are three possible scenarios for the present-day makeup of HD 15337 b: a primordial envelope with a metallicity $>50\times$ solar, a high-metallicity secondary atmosphere, or a silicate-rich bare-core planet. Each of these scenarios is consistent with an atmospheric metallicity greater than $50 \times$ solar.

While the transit depth of HD 15337 b is relatively small compared to that of the other COMPASS targets \compass (for comparison, HD 15337 c has an $R_p/R_*$ of roughly $800$ ppm versus $\sim360-390$ ppm for HD 15337 b), the brightness of the star allows for very high-precision photometry, making it a promising target for future observations. Additionally, NIRSpec/G395H is less than ideal for detecting steam atmospheres, as offsets between the detectors can obscure the slope of the water feature between 3.3 and 4 $\mu$m, which is the only significant water feature captured by NIRSpec/G395H \citep{Coulombe2025}. We there suggest that it may be worthwhile to observe this target in the future during the transit or secondary eclipse either using NIRISS/SOSS, which captures a number of significant water features at shorter wavelengths, or with NIRSpec/G395M, which only uses NRS1 and therefore produces no offset in the spectrum.

\section{Acknowledgments}
The data products for this paper can be found on Zenodo in the following repository DOI: \href{https://zenodo.org/records/25309364?token=eyJhbGciOiJIUzUxMiJ9.eyJpZCI6ImVkMGE1YTk2LTlkNDQtNDRjMC1iZWMyLTZkNTkwZmQ2OGIwNCIsImRhdGEiOnt9LCJyYW5kb20iOiI2NmQ3NmU2YWQ0MGU5NmJkYzNhMDVjNzRjN2M4OTZkZSJ9.l1Rt8QV09yKd6FkBzQnh40s4tyWrSrjtH3xyA5_8Hw65hPyBQJcn9E-BBFWH1aBytdwV-f11Qm8OaYTcZkcVhA}{10.5281/zenodo.25309363}.

This work is based on observations made with the NASA/ESA/CSA James Webb Space Telescope. The data were obtained from the Mikulski Archive for Space Telescopes at the Space Telescope Science Institute, which is operated by the Association of Universities for Research in Astronomy, Inc., under NASA contract NAS 5-03127 for JWST. These observations are associated with program $\#$2512, 
and can be found at DOI:\href{https://archive.stsci.edu/doi/resolve/resolve.html?doi=10.17909/d5f4-eh17}{10.17909/d5f4-eh17}. 


This research has made use of the NASA Exoplanet Archive, which is operated by the California Institute of Technology, under contract with the National Aeronautics and Space Administration under the Exoplanet Exploration Program.

Support for this work was provided to A.G., N.M.B., A.A., N.S., T.G., and Y.T. by NASA’s Interdisciplinary Consortia for Astrobiology Research (NNH19ZDA001N-ICAR) under award number 80NSSC21K0597.

This material is based upon work supported by the National Science Foundation Graduate Research Fellowship under Grant No. 2240310. Any opinions, findings, and conclusions or recommendations expressed in this material are those of the author(s) and do not necessarily reflect the views of the National Science Foundation.

This material is based upon work supported in part by the U.S. National Science Foundation under award number AST-2425074 and by the State of California. Any opinions, findings and conclusions or recommendations expressed in this material are those of the author(s) and do not necessarily reflect the views of the National Science Foundation or the State of California.

This work benefited from the 2025 Exoplanet Summer Program in the Other Worlds Laboratory (OWL) at the University of California, Santa Cruz, a program funded by the Heising-Simons Foundation and NASA.

A.G. would like to thank Sarah Blunt, Courtney Carreira, Mika Lambert, and Aditya Sengupta for conversations that contributed to the development of this manuscript.

Co-author contributions: A.G. led the data reductions with significant contributions from both T.A.G. and N.L.W. NEB led the interpretation of the atmosphere. N.L.W. performed the second data reduction and analysis. N.M.B. provided significant input on the structure and contents of the manuscript. A.A. provided interior models and Y.T. provided atmospheric escape models. All authors provided discussion and feedback throughout the reduction and interpretation process as well as providing comments on the manuscript.

\textit{Software:} In addition to the software cited in the text, this work made use of \texttt{matplotlib} \citep{matplotlib}, \texttt{numpy} \citep{numpy}, \texttt{pandas} \citep{pandas_code, pandas_proceeding}, \texttt{astropy} \citep{astropy:2013, astropy:2018, astropy:2022}, \texttt{scipy} \citep{2020SciPy-NMeth}.

\begin{appendix}

\section{Investigations regarding noise features} \label{sec:appendix-noise}

In order to investigate the origin of the
noise features we are seeing both in- and out-of-transit in the white light curves (most notably centered around the transit) in Figures \ref{fig:quadratic wlc} and \ref{fig:linear wlc}, 
we look into whether astrophysical effects could create the noise features as well as possible instrumental causes. 

\begin{figure*}[t!]
    \centering
    \includegraphics[width=0.75\linewidth]{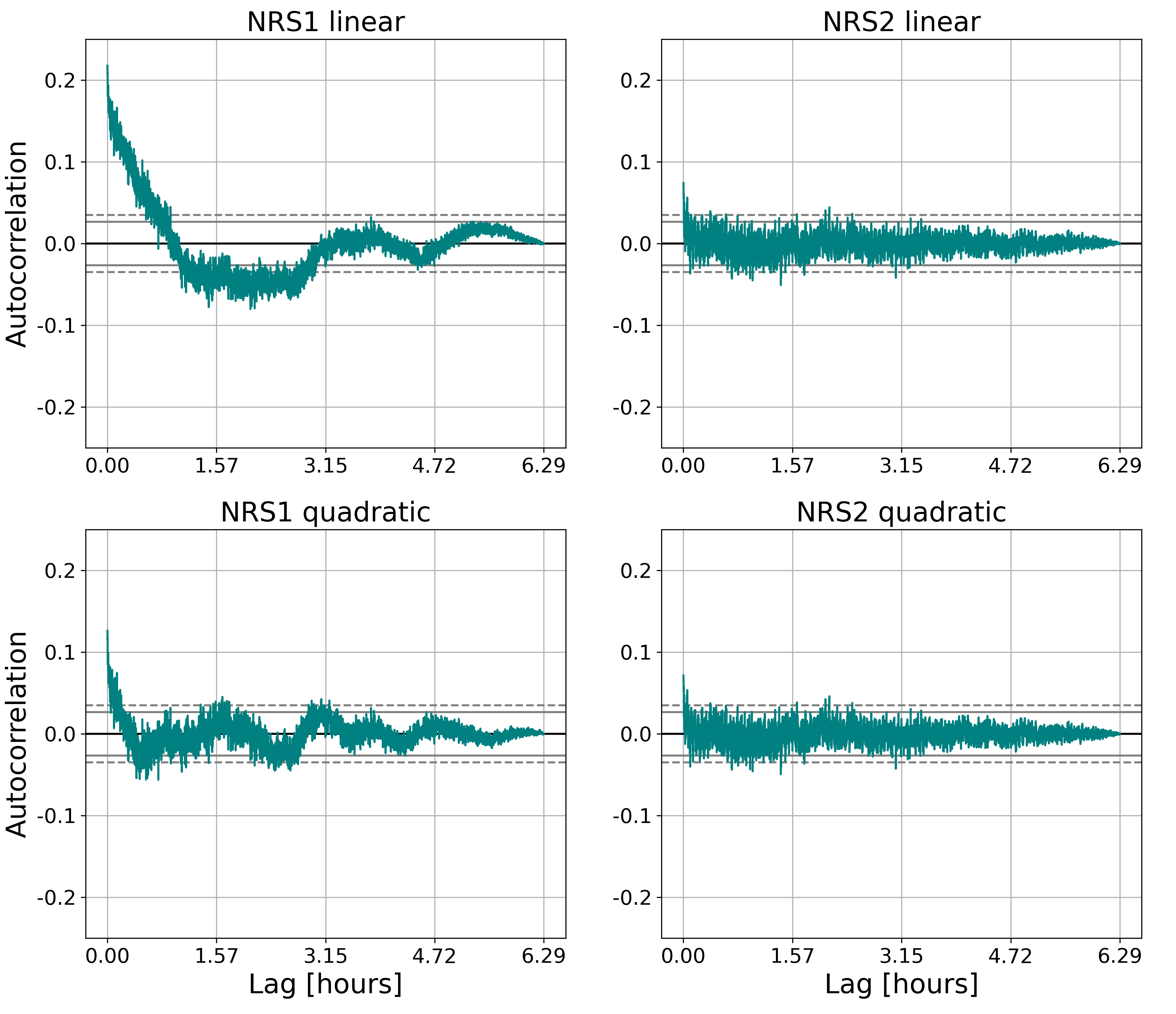}
    \caption{Autocorrelation plots of the linear and quadratic residuals for NRS1 and NRS2 from the \jedi reduction. There is no strong periodic signal present in NRS1 or NRS2 for both the linear and quadratic systematic models, indicating that there is no signal that is strongly present above the noise floor of the data. The structure is also different between NRS1 and NRS2, again for both models, indicating that any present structure in the white light curves is not correlated between the two detectors. The \texttt{Eureka!} reductions --- not shown here --- have similar autocorrelation plots, also indicating that the data is not correlated between detectors.}
    \label{fig:autocorrelation}
\end{figure*}

To determine whether astrophysical effects could be creating the noise features we see in Figures \ref{fig:quadratic wlc} and \ref{fig:linear wlc}, 
we plot the autocorrelation of the linear and quadratic residuals for both NRS1 and NRS2, as seen in Figure \ref{fig:autocorrelation}. The autocorrelations for NRS1 and NRS2 do not appear to have the same structure at similar lags. This implies that the noise present in the two detectors is not correlated in time with each other, which further suggests that it is not an astrophysical effect. 
Additionally, the residuals for NRS1 show more overall structure for the linear model than the quadratic model. 
This is likely due to the nonlinear nature of the slope of the white light curve, which is accounted for in the quadratic model. Finally, we also calculate the correlation between NRS1 and NRS2 using both the Pearson and Spearman's rank correlation coefficients using \texttt{scipy.stats} \citep{2020SciPy-NMeth} in order to further validate our conclusion that the data are not correlated between the two detectors. Our values for both Pearson and Spearman's rank correlation coefficients (reported in Table \ref{tab:correlation coeff}) for the linear and quadratic systematic models are close to 0, meaning that there is no significant correlation between the two sets of data (NRS1 and NRS2).

\begin{table}[b!]
    \centering
    \begin{tabular}{c|c|c}
         Model&  Pearson (p-value)&Spearman's rank (p-value)\\\hline
         Linear& 
     $0.028 (0.04)$&$0.030 (0.03)$\\
 Quadratic& $0.012 (0.39)$&$0.011 (0.414)$\\\end{tabular}
    \caption{Pearson and Spearman's rank correlation coefficients between NRS1 and NRS2 for both linear and quadratic systematic models 
    for the \jedi reduction.}
    \label{tab:correlation coeff}
\end{table}

It has previously been noted that there are differences in the instrumental effects of NRS1 and NRS2. We can see a nonlinear slope in our white light curve of NRS1 (most notably in Figure \ref{fig:linear wlc}) that is not present in NRS2. 
Both a linear slope \citep[e.g.,][]{espinoza} and a quadratic trend \citep[e.g.,][etc.]{Moran_2023, AdamsRedai_2025_gj357b} have been observed in other transit observations using NIRSpec/G395H in the BOTS mode. 
\citet{alam_2026} additionally investigate charge migration and residual nonlinearity on the NIRSpec detectors in BOTS mode and report three times larger deviations from linearity for NRS1 than for NRS2. 
As there are no mitigation techniques available at this point, we leave follow-up studies and mitigation strategies for the residual nonlinearities to future work. \citet{Birkmann22} also note that NRS2 has higher total white noise than NRS1 as a result of lower throughput in NRS2. This is also reflected in our white light curves. The noted differences in instrumental noise effects between the two detectors lead to the possibility that the systematics we see in our white light curves in Figures  \ref{fig:quadratic wlc} and \ref{fig:linear wlc} are due to currently unaccounted for instrumental effects.

We do note that the timescales of the noise features mentioned in Section \ref{sec:jedi}  ($\sim27 - 70$ minutes for NRS1 and $\sim23 - 105$  minutes for NRS2) overlap with the stellar granulation timescales of $43.65^{+16.9}_{-14.7}$ minutes found by \citet{Anna2025}  for the K dwarf HD 166620, a similar star to HD 15337.  However, as the noise is not correlated between NRS1 and NRS2, we see no motivation for further investigation or implementing techniques to mitigate possible granulation noise, especially since we do not claim feature detections in the resulting spectrum (see Section \ref{sec:spec}).
\end{appendix}

\bibliography{sample631}{}
\bibliographystyle{aasjournal}







\end{document}